\documentclass[trackchanges]{aastex7}

\usepackage{url}
\usepackage{subfig}
\usepackage{wrapfig}
\usepackage{graphicx}
\usepackage{caption}

\newcommand{\jwst}{\textit{JWST}}

\newcommand{\spitzer}{\textit{Spitzer}}
\newcommand{\tess}{\textit{TESS}}

\newcommand{\dioxide}{CO$_2$}
\newcommand{\coo}{CO$_2$}
\newcommand{\soo}{SO$_2$}

\newcommand{\water}{H$_2$O}

\newcommand{\sulfide}{H$_2$S}

\newcommand{\enstatite}{MgSiO$_3$}
\newcommand{\forsterite}{Mg$_2$SiO$_4$}

\newcommand{\rearth}{$R_\oplus$}
\newcommand{\mearth}{$M_\oplus$}

\newcommand{\rsun}{$R_\odot$}
\newcommand{\msun}{$M_\odot$}

\newcommand{\degree}{$^{\circ}$}

\newcommand{\ltt}{LTT~9779~b}
\newcommand{\eureka}{\texttt{Eureka!}}

\shorttitle{\dioxide{} and \water{} in \ltt{}}
\shortauthors{Brande et al.}

\newcommand{\APL}{Johns Hopkins APL, 11100 Johns Hopkins Rd, Laurel, MD 20723, USA}
\newcommand{\KU}{Department of Physics and Astronomy, University of Kansas, 1082 Malott Hall, 1251 Wescoe Hall Dr., Lawrence, KS 66045, USA}
\newcommand{\McGillEPS}{Department of Earth \& Planetary Sciences, McGill University, 3450 University St, Montréal, H3A 2A7, Canada}
\newcommand{\McGillPhys}{Department of Physics, McGill University, 3600 University St, Montreal, QC H3A 2T8, Canada}

\newcommand{\UDP}{Instituto de Estudios Astrof\'{\i}sicos, Facultad de Ingenier\'{\i}a y Ciencias, Universidad Diego Portales, Av. Ej\'ercito Libertador 441, Santiago, Chile}
\newcommand{\CATA}{Centro de Excelencia en Astrof\'{\i}sica y Tecnolog\'{\i}as Afines (CATA), Camino El Observatorio 1515, Las Condes, Santiago, Chile}
\newcommand{\UBC}{ Department of Physics and Astronomy, University of British Columbia, Vancouver, BC, Canada}

\newcommand{\iREX}{Institut Trottier de recherche sur les exoplanètes, D\'epartement de Physique, Universit\'e de Montr\'eal, Montr\'eal, Qu\'ebec, Canada}
\newcommand{\UNM}{Department of Physics and Astronomy, University of New Mexico, 210 Yale Blvd NE, Albuquerque, NM 87106, USA}
\newcommand{\UMD}{Department of Astronomy, University of Maryland, PSC 1113, 4296 Stadium Dr., College Park, MD 20742}
\newcommand{\MPIA}{Max Planck Institute for Astronomy, K\"{o}nigstuhl 17, 69117 Heidelberg, Germany}
\newcommand{\STSCI}{Space Telescope Science Institute, 3700 San Martin Dr., Baltimore, MD 21218, USA}
\newcommand{\UoN}{School of Science, University of Newcastle, Callaghan, NSW, Australia}

\begin{document}

\title{Carbon dioxide and evidence for water in the hottest known exo-Neptune}

\author[0000-0002-2072-6541]{Jonathan Brande}
\email{jbrande@umd.edu}
\correspondingauthor{Jonathan Brande, jbrande@umd.edu}
\affiliation{\UMD}
\affiliation{\KU}

\author[]{Ian J.\ M.\ Crossfield}
\email{ianc@ku.edu}
\affiliation{\KU}

\author[0000-0002-0786-7307]{Reza Ashtari}
\email{Reza.Ashtari@jhuapl.edu}
\affiliation{\APL}

\author[0000-0001-7714-7551]{K. Angelique Kahle} 
\email{kahle@mpia.de}
\affiliation{\MPIA}  
\affiliation{Department of Physics and Astronomy, Heidelberg University, Im Neuenheimer Feld 226, 69120 Heidelberg, Germany}

\author[0000-0003-4241-7413]{Megan Weiner Mansfield}
\email{mwm@umd.edu}
\affiliation{\UMD}

\author[0000-0001-9521-6258]{Vivien Parmentier} 
\email{vivien.parmentier@oca.eu} 
\affiliation{Universite Cote d'Azur, Av. Valrose, 06000 Nice, France}


\author[0000-0002-6980-052X]{Hayley Beltz}
\email{hbeltz@ku.edu}
\affiliation{\KU}
\affiliation{\UMD}

\author[0009-0002-9657-6874]{Sean Collins}  
\email{scolli05@student.ubc.ca} 
\affiliation{\UBC} 
\affiliation{\iREX}
\affiliation{\McGillPhys}

\author[0000-0002-1221-5346]{David R. Coria}
\email{drcoria@unm.edu}
\affiliation{\UNM}

\author[0000-0001-6129-5699]{Nicolas B. Cowan} 
\email{nicolas.cowan@mcgill.ca}
\affiliation{\McGillPhys}  
\affiliation{\McGillEPS}  

\author[0000-0002-6939-9211]{Tansu Daylan}
\email{tansu@wustl.edu}
\affiliation{Department of Physics and McDonnell Center for the Space Sciences, Washington University, St. Louis, MO 63130, USA}


\author[0000-0003-2313-467X]{Diana Dragomir} 
\email{dragomir@unm.edu}
\affiliation{\UNM}  

\author[0000-0002-2341-3233]{Emma Esparza-Borges}
\email{}
\affiliation{Instituto de Astrof\'isica de Canarias, E-38200 La Laguna, Tenerife, Spain}
\affiliation{Departamento de Astrof\'isica, Universidad de La Laguna, E-38206 La Laguna, Tenerife, Spain}

\author[0000-0001-5442-1300]{Thomas M.\ Evans-Soma}
\email{tom.evans-soma@newcastle.edu.au}
\affil{\UoN}

\author[0000-0002-9464-8101]{Adina D. Feinstein}
\email{adina@msu.edu}
\affiliation{Department of Physics and Astronomy, Michigan State University, East Lansing, MI 48824, USA}

\author[0000-0002-9843-4354]{Jonathan J. Fortney}
\email{jfortney@ucsc.edu}
\affiliation{Department of Astronomy and Astrophysics, University of California, Santa Cruz, Santa Cruz, CA 95064, USA}

\author[0000-0001-5541-6087]{Neda Hejazi}
\email{nhejazi@academicos.uta.cl}
\affiliation{Instituto de Alta Investigac\'ion, Universidad de Tarapac\'a,
Casilla 7D, Arica, Chile}

\author[0000-0001-8832-4488]{Daniel Huber}
\email{huberd@hawaii.edu}
\affiliation{Institute for Astronomy, University of Hawai'i, 2680 Woodlawn Drive, Honolulu, HI 96822, USA}

\author[0000-0003-2733-8725]{James S. Jenkins} 
\email{james.jenkins@mail.udp.cl} 
\affiliation{\UDP}
\affiliation{\CATA}  

\author[0000-0003-3759-9080]{Tiffany Kataria}
\email{tiffany.kataria@jpl.nasa.gov}
\affiliation{Jet Propulsion Laboratory, California Institute of Technology, Pasadena, CA 91109, USA}

\author[0000-0003-0514-1147]{Laura Kreidberg}
\email{kreidberg@mpia.de}
\affiliation{\MPIA}

\author[0000-0003-3204-8183]{Mercedes L\'opez-Morales}
\email{mlopez-morales@stsci.edu}
\affiliation{\STSCI}

\author[0000-0003-3667-8633]{Joshua D. Lothringer} 
\email{jlothringer@stsci.edu}
\affiliation{\STSCI}  

\author[0000-0003-0217-3880]{Isaac Malsky}
\email{isaac.n.malsky@jpl.nasa.gov}
\affiliation{Jet Propulsion Laboratory, California Institute of Technology, Pasadena, CA 91109, USA}

\author[0000-0002-7500-7173]{Annabella Meech}
\email{}
\affiliation{\STSCI}

\author[0000-0001-6086-4175]{Nishil Mehta}
\email{nishil.mehta@oca.eu}
\affiliation{Universite Cote d'Azur, Av. Valrose, 06000 Nice, France} 

\author[0000-0003-1622-1302]{Sagnick Mukherjee}
\altaffiliation{51 Pegasi b Fellow}
\email{smukhe50@asu.edu}
\affiliation{School of Earth and Space Exploration, Arizona State University, Tempe, AZ, USA}

\author[0000-0001-8504-5862]{Catriona A. Murray}
\email{catriona.murray@colorado.edu}
\affiliation{Department of Astrophysical and Planetary Sciences, University of Colorado Boulder, Boulder, CO 80309, USA}

\author[0000-0003-0987-1593]{Enric Pall\'e}
\email{epalle@iac.es}
\affiliation{Instituto de Astrof\'isica de Canarias, E-38200 La Laguna, Tenerife, Spain}
\affiliation{Departamento de Astrof\'isica, Universidad de La Laguna, E-38206 La Laguna, Tenerife, Spain}

\author[0009-0000-2075-1109]{Jason Pero}
\email{jpero@ku.edu}
\affiliation{\KU}

\author[0000-0001-7047-8681]{Alex S. Polanski}
\altaffiliation{Percival Lowell Fellow}
\email{aspolanski@lowell.edu}
\affiliation{Lowell Observatory, 1400 W Mars Hill Road, Flagstaff, AZ 86001, USA}

\author[0000-0002-4678-8361]{Ricardo Ram\'irez}
\email{rramirez@das.uchile.cl}
\affiliation{\UDP}
\affiliation{Departamento de Astronom\'ia, Universidad de Chile, Camino el Observatorio 1515, Las Condes, Santiago, Chile}

\author[0000-0001-8018-0264]{Suman Saha}  
\email{suman.saha@mail.udp.cl}
\affiliation{\UDP}
\affiliation{\CATA} 

\author[0000-0001-9987-467X]{Jared Splinter}  
\email{jared.splinter@mail.mcgill.ca}
\affiliation{\McGillEPS}  

\author[0000-0003-1131-8922]{Sarah Stamer}  
\email{sstamer@unm.edu} 
\affiliation{\UNM}  

\author[0000-0002-7352-7941]{Kevin B. Stevenson}
\email{Kevin.Stevenson@jhuapl.edu}
\affiliation{\APL}

\author[0000-0003-2854-765X]{Olivia Venot}
\email{olivia.venot@lisa.ipsl.fr}
\affiliation{Universit\'e Paris Cit\'e and Univ Paris Est Creteil, CNRS, LISA, F-75013 Paris, France}

\author[0000-0002-3696-2127]{Md Abdullah Al Zaman}
\email{abdullah.alzaman@ku.edu}
\affiliation{\KU}

\author[0000-0002-8706-6963]{Xi Zhang}
\email{xiz@ucsc.edu}
\affiliation{Department of Earth and Planetary Sciences, University of California Santa Cruz, Santa Cruz, CA 95064, USA}

\begin{abstract}

Despite its name, the hot Neptune desert is not totally devoid of planets. How these planets retain their atmospheres against stellar irradiation is an open question, potentially due to high atmospheric metallicity and low stellar activity. Complicating this, migration may also strongly shape the desert, as stars hosting desert planets have high metallicity much like Hot Jupiter hosts. As such, some desert planets may be stripped Hot Jupiter cores, and we test this using the hottest known exo-Neptune $(T_{eq}\sim2000~\mathrm{K})$ and desert denizen \ltt{}. We observe strong \dioxide{} absorption and find evidence for \water{} in \ltt{}'s atmosphere from \jwst{}/NIRSpec G395H secondary eclipse spectroscopy, taken from phase curve observations. Previous \spitzer{} observations hinted at molecular absorption at 3.5 and $4.5\mu$m. \jwst{}/NIRISS transmission spectroscopy found no strong molecular absorption due to aerosols or high metallicity, while a NIRISS phase curve found water absorption and high albedo due to silicate clouds. 
Our atmospheric modeling indicates that \ltt{} has high metallicity ([Fe/H]$=1.76^{+0.35}_{-0.27}, \sim~58~\times$~Solar) and stellar C/O$=0.45^{+0.16}_{-0.22}$. As the hottest known exo-Neptune, \ltt{}'s formation history is of particular interest, though it is yet to be determined whether it maintained its primordial mass and atmosphere or was born as a proto-Hot Jupiter that had most of its mass stripped away as it migrated to its current ultrahot orbit.

\end{abstract}




\section{Introduction} 

\begin{wrapfigure}[24]{R}{0.5\textwidth}
    \centering
    \includegraphics[width=0.99\linewidth]{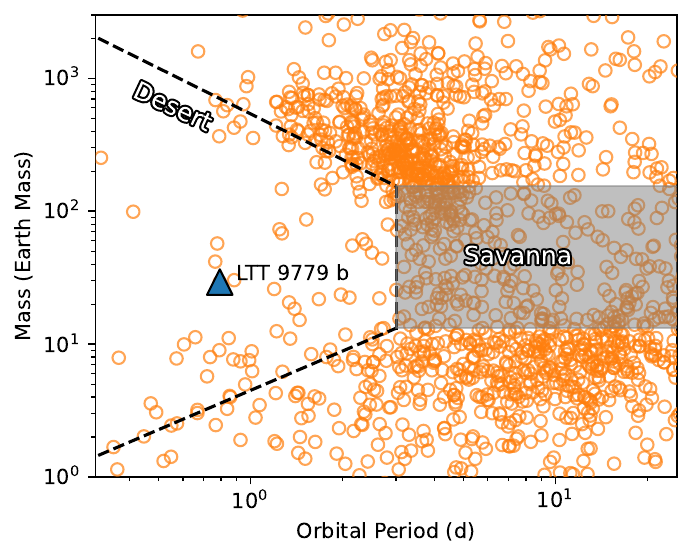}
    \caption{Mass-period plot showing \ltt{}'s position in the Neptune desert. The shaded region denotes the "Neptune savanna", a region of lower planet occurrence rates, but not near-total absence \citep{Kalman2023,Castro-Gonzalez2024}.}
    \label{fig:ltt9779b_desert}
\end{wrapfigure}

The ultrahot Neptune \ltt{} is the hottest known Neptune-sized exoplanet, with an equilibrium temperature of $\sim2000$~K \citep{Jenkins2020, Saha2025}. Distinct in both size and mass from the well-known Hot Jupiters and rocky terrestrial exoplanets, \ltt{} is deep in the Neptune desert \citep[as seen in Fig. \ref{fig:ltt9779b_desert},][]{Mazeh2016} where Neptune-sized planets are observed to be rare at short orbital periods. Several mechanisms have been proposed to explain this lack of planets, including atmospheric mass loss \citep[both photoevaporative and core-powered,][]{Owen2017, Ginzburg2018}, as well as the endpoints of migration for higher-mass planets \citep{Bailey2018, Owen2018}. Despite these predictions, a few planets are known to inhabit the desert. 
Several of these planets are good targets for further characterization (among the best of which is \ltt{}) as ranked by their transmission and emission spectroscopy metrics \citep{Kempton2018}. Many studies of these planets in and around the desert investigate atmospheric escape processes as a potential shaper of the Neptune desert \citep[often probing the 10,830 \AA{} metastable helium line:][]{Oklopcic2018, Vissapragada2022, Vissapragada2024, Saidel2025a, Saidel2025b}, but 
also include broader atmospheric spectroscopy (in both transmission and/or emission) to probe their atmospheric chemistry, formation, and evolutionary processes \citep[][]{Knutson2011, Wakeford2017, Chachan2019, Brande2022}. 

The question of how planets persist within the desert is also an open area of research, whether they formed in-situ or entered the desert through evolutionary processes or migration. 
Desert planets could be the result of large core formation through collisions between terrestrial planets in their systems' early history \citep[e.g., TOI-1853~b and TOI-1824~b,][]{Naponiello2023, Lange2024}. They may also form as Neptune-sized planets to begin with, and then migrate inwards to enter the desert. In this case, the critical question is how these planets avoided runaway gas accretion \citep[perhaps due to low core mass, or late formation after the gas disk has already dispersed,][]{Lee2019}, as well as avoided atmospheric mass loss to remain Neptune-sized. Finally, desert planets may be the remnants of larger planets that underwent massive atmosphere loss. While photoevaporation is not thought to be a strong shaper of the upper boundary of the Neptune desert \citep{Owen2018, Vissapragada2022}, planets migrating inwards to enter the desert may also lose their atmospheres through other processes like Roche Lobe overflow \citep{Hallatt2025, Hallatt2026b}. 
These remnant cores (now with smaller, more metal-rich envelopes) survive stable to further atmospheric loss. Evidence that desert planets may be stripped Hot Jupiters is implied by the host star metallicities of these populations compared to longer-orbit Neptunes and hot terrestrials. Both desert planets and Hot Jupiters appear to have enhanced host star metallicity, while the warm Neptunes and terrestrials have host star metallicities closer to Solar values \citep{Vissapragada2025}. Similarly, \citet{Hallatt2025} investigate desert planet host star kinematics to show these hosts are older than typical Hot Jupiter hosts, consistent with the stripping hypothesis if the major atmospheric loss occurs after Hot Jupiter formation. 

Here we present the secondary eclipse spectrum of \ltt{}, as observed by the Near Infrared Spectrograph (NIRSpec) on the James Webb Space Telescope (\jwst{}), confirming the presence of carbon dioxide and finding evidence for water. We also find \ltt{} to have high metallicity, confirming earlier indications from \spitzer{} thermal emission observations \citep{Crossfield2020, Dragomir2020} and CHEOPS optical eclipses \citep{Hoyer2023, Saha2025}, as well as \jwst{} NIRISS transmission observations \citep{Radica2024}, and NIRSpec phase-resolved spectroscopy \citep{Ashtari2025}.

\section{Target and Previous Observations}

\ltt{} is a 4.7 \rearth{}, 29.3 \mearth{} planet on a 0.79 d orbit around its host star (0.949 \rsun{}, 0.77 \msun{}, 5443 K, G7V) \citep{Jenkins2020, Saha2025}. \ltt{} has a bulk density similar to the Solar system ice giants ($\sim1.6$ g/cc) and, as such, must have retained a significant gaseous envelope. 
The host star, LTT~9779, is unusually quiescent, lacking much of the high energy flux that would otherwise result in photoevaporative outflows from the planet \citep{FernandezFernandez2024}. Consistent with this characterization of the host star, previous studies have failed to detect escaping helium from \ltt{} \citep{Vissapragada2024}. 
This retention of its atmosphere allows for deeper characterization of a rare and extreme planetary environment. 

Given its rich observing potential, \ltt{} has already been the focus of intensive follow-up observations. Combining secondary eclipse observations from the Spitzer Space Telescope and \tess{}, \citet{Dragomir2020} found evidence for molecular absorption (CO or \coo{}) over a pure blackbody spectrum and no thermal inversion in \ltt{}'s atmosphere. In a companion paper, \citet{Crossfield2020} used \spitzer{} observations of the planet's entire phase curve to measure its longitudinal heat transport, finding no significant hotspot offset and a day/night temperature contrast of 1110 K, indicating super-Solar atmospheric metallicity and high Bond albedo ($0.72\pm0.12$). Subsequent observations with CHEOPS and TESS also find a highly reflective atmosphere with a geometric albedo of $0.73\pm0.11$ and super-Solar metallicity \citep[$>30\times$ or $>200\times$, depending on the efficiency of heat redistribution in \ltt{}'s atmosphere,][]{Saha2025}. To reach this albedo, \citet{Saha2025} require the condensation of \enstatite{} clouds, and for physically-consistent atmospheres at these metallicities, they also require that TiO and VO condense out of \ltt{}'s upper atmosphere. This lack of metal oxides is consistent with a ground-based non-detection of these species by \citet{Vaughan2025}.  

Luckily, \ltt{} is the focus of two \jwst{} observing programs. The first (GTO 1201, PI: D. Lafreniere), observed a full phase curve with \jwst{}'s Near Infrared Imager and Slitless Spectrograph (NIRISS, $0.6-2.8\mu$m). Analysis of the planet's transit spectrum shows muted spectral features, either due to high metallicity, high altitude aerosols, or both, and could not confidently distinguish between these scenarios \citep{Radica2024}. \ltt{}'s NIRISS eclipse spectrum shows highly reflective clouds on the planet's western (morning) terminator, which are not observed on the eastern (evening) terminator, yielding an asymmetric dayside \citep{Coulombe2025}.  From these results, it appears that \ltt{} has an east-west equatorial jet, 
advecting cooler air over the morning terminator, allowing for silicate cloud condensation on both the planet's nightside as well as western dayside. These nightside clouds can also suppress phase curve offsets without the need for high atmospheric metallicity \citep{Parmentier2021}, in contrast to \citet{Crossfield2020}.

The NIRISS data primarily constrain the planet's metallicity \citep[a $3\sigma$ upper limit of $\mathrm{[Fe/H]}<1.54$,][]{Coulombe2025} and aerosol content 
as the broadband secondary eclipse depth in the NIRISS bandpass is $<200$ ppm, nearly half of which is contributed by reflected stellar light. As \ltt{}'s peak thermal emission is $\sim1.5\mu$m, 
we need to go further into the infrared to reach more favorable planet-star contrast and have a better chance of observing strong individual absorption features (e.g. from \water{}, \dioxide{}, or CO) which have not yet been able to be observed spectroscopically. As such, we observed a full phase curve of \ltt{} with NIRISS/G395H \citep[GO 3231, PI: I. Crossfield,][]{Ashtari2025}, and in this paper present an analysis of the planet's secondary eclipse spectrum from these data.

\section{NIRSpec Observations, Data Reduction, and Spectral Extraction}

We observed a full phase curve of \ltt{} beginning on 2024-10-17 lasting 21.6 hours, covering two eclipses and one transit. We conducted target acquisition on a J=12.8 star $24^{\prime\prime}$ away, using NIRSpec's Wide Angle Target Acquisition (WATA) mode, the SUB32 subarray, F110W filter, the NRSRAPID readout pattern, 3 groups/integration, and a single integration. We observed with the G395H high-resolution grism (R$\sim2700$) and F290LP filter, the NRSRAPID readout pattern, seven groups per integration, and 10276 integrations, totaling 20.6 hours of science time. A summary of these observations is given in Table \ref{tab:jwst_obs}. 
We reduced these data independently using the \texttt{Eureka!} \citep{Bell2022} and \texttt{Tiberius} \citep{Kirk2017,Kirk2021} pipelines to obtain a robust emission spectrum not biased by the choice of any particular code. Our data may be accessed from the MAST archive at \dataset[doi:10.17909/qc4j-tp93]{https://dx.doi.org/10.17909/qc4j-tp93}.


\begin{table}[b]
\scriptsize
    \centering
    \begin{tabular}{lllllrrrr} \hline \hline
        Target & RA & DEC & Grating/Filter & Subarray & 
        Groups/Int & Int/Exp & Exp & Total Exp. Time \\
         & J2000 & J2000 &  &  &  &  &  & (s) \\ \hline        
        
        Acquisition Target & 23 54 42.0704 & -37 37 51.74 & F110W & SUB32 & 3 & 1 & 1 & 0.08 \\
        \ltt{} & 23 54 40.5408 & -37 37 41.64 & G395H/F290LP & SUB2048 & 7 & 10276 & 1 & 74362.068 \\ \hline
    \end{tabular}
    \caption{Parameters for our observations. Both TA and science observations were taken with the NRSRAPID readout pattern, and TA was conducted using the Wide Angle Target Acquisition mode.}
    \label{tab:jwst_obs}
\end{table}


\subsection{\texttt{Eureka!} Reduction and Fitting}
Including only the first and last observing segments which contain the eclipses, we reduced our observations with \eureka{} \citep[v1.1.2,][]{Bell2022}, the open source \jwst{} reduction and analysis package, which provides a user-friendly interface to the standard STScI \texttt{jwst} pipeline \citep[v1.15.1,][]{bushouse_2025_14597407}. 
In addition to the standard early-stage reduction steps, we also performed group-level background subtraction on the uncalibrated data files in Stage 1, which also serves to correct for the so-called $1/f$ noise present in \jwst{} observations \citep[see, e.g.][]{Rustamkulov2023}. 
We used both NIRSpec detector arrays (NRS1 and NRS2).
For the NRS1 detector, we extracted the spectrum between 
$2.745-3.720\mu$m, avoiding the especially faint parts of the detector at bluer wavelengths, and for the NRS2 detector, we extracted the spectrum from the entire detector ($3.82-5.178\mu$m). In both NRS1 and NRS2, we extracted the spectrum with a 4-pixel half-width, centered on the curvature-corrected trace as identified in the median frame, and used a 12-pixel half-width for background subtraction. We subtracted the background using the median of the background extraction aperture, and masked all pixels outside $10\sigma$ from this median. We found the observations to be stable, with white lightcurve mean absolute difference (MAD) values of $<150$ ppm in NRS1 and $<200$ ppm in NRS2. Both detectors showed clear eclipses at both eclipse epochs. The NRS1 data showed a strong decaying exponential ramp systematic extending over the entire phase curve observation, although it effectively settled by the second eclipse. The NRS2 data showed no significant visit-long systematic effects, and both detectors clearly showed the phase curve flux modulation expected for this planet. 

\subsubsection{Extracting and Fitting Lightcurves from the \eureka{} Reduction}
We extracted both the white lightcurves from NRS1 and NRS2 as well as spectral lightcurves from 25 equal-width bins in NRS1 and 35 in NRS2 to obtain an $R\sim100$ emission spectrum of \ltt{}. We first performed a joint fit of the white lightcurves in both detectors for each eclipse using the \texttt{batman} \citep{Kreidberg2015} eclipse model as exposed in \eureka{} in order to fix the planet eclipse parameters to be used in the spectral lightcurve fits. Assuming a perfectly circular orbit \citep[$e=0$, consistent with][]{Jenkins2020, Edwards2023b}, we fixed the planet period, inclination, and $a/R_*$ to the values from a recent re-analysis of the total transit and radial velocity data for the system, including more recent \tess{} observations in 2023 \citep{Saha2025}, and fit for the eclipse time and planet flux. In order to fit the aforementioned systematic effects, as well as the phase curve flux modulation, we fit the data with the following lightcurve model: 

$$L(\mathbf{t})=E(\mathbf{t})R(\mathbf{t})P(\mathbf{t})C(\mathbf{t}),$$
where $E(\mathbf{t})$ is the \texttt{batman} eclipse model, the exponential ramp is described by $R(\mathbf{t})~= 1+r_0\exp(-r_1 (\mathbf{t}-t_0))$, a polynomial trend by $P(\mathbf{t})~= c_0+c_1(\mathbf{t-\overline{t}})$, and the phase curve variations by $C(\mathbf{t})~= 1+a_0(\cos\phi(\mathbf{t})-1)+a_1\sin\phi(\mathbf{t})$. In these models, $\mathbf{t}$ is the time array, $t_0$ the time of the first exposure, and $\phi(\mathbf{t})=(2\pi / P_{orb})(\mathbf{t}~-~T_{ecl})$.

We also allow for some error inflation to aid sampling, up to a $5\times$ multiplier. Posterior sampling was performed using nested sampling as implemented in \texttt{dynesty} \citep{Skilling2004, Speagle2020}, with 400 live points and a tolerance of 0.1. The white-lightcurve model parameters are shown in Table \ref{tab:lc_fit} and the fits and posteriors are shown in Appendix \ref{sec:aux-plots}. 

For the spectral lightcurves, we again fixed $e,\ P,\ i,$ and $a/R_*$ to the values from \citep{Saha2025} and fixed the eclipse times to those found in the white-lightcurve fits. We also fit for the same systematics to detrend the lightcurves, and allowed for up to a $3\times$ error multiplier. As with the white lightcurves, we used the \texttt{batman} eclipse model and \texttt{dynesty} for sampling, again using 400 live points and a tolerance of 0.1. Our reduction steps and lightcurve fitting yielded a final spectral precision that nearly reaches the photon-noise expectation as calculated by \texttt{PandExo} \citep{Batalha2017}. The eclipse spectrum is shown in Figure \ref{fig:ecl-spec}. 

\subsection{\texttt{Tiberius} Reduction and Fitting}
To provide an independent reduction of the full phase curve data, we also used \texttt{Tiberius}~\citep[version $1.0.2$,][]{Kirk2017,Kirk2021} alongside the JWST Science Calibration Pipeline ~\citep[version $1.17.1$,][]{bushouse_2025_14597407}. \texttt{Tiberius} is a python library that provides utilities to reduce time series data and fit transit light curves. 

Starting from the S0 \texttt{\_uncal} files, we applied the standard JWST pipeline steps for near-IR TSO data. During this step we additionally correct for $1/f$ noise~\citep[e.g.,][]{Rustamkulov2023}, for which we mask bad pixels and the stellar trace based on a median frame of all \texttt{\_uncal} files. Outlier pixels above a $15\sigma$ threshold in the calibrated fits files were replaced with the median value for the corresponding pixel across the time series. 

For each column along the dispersion axis, we extract the spectra in a 12-pixel aperture centered on the center of the stellar trace. To determine the trace position, we fitted Gaussians along the rows in the cross-dispersion direction. The positions of these Gaussians were then used to fit a fourth-order polynomial to the stellar trace. The background is subtracted for each column, using the median of all pixels outside a 20 pixel aperture centered on the center of the stellar trace. Therefore, 11 pixels per column were used to estimate the corresponding background. The background-subtracted flux inside the 12-pixel aperture was then added to obtain the extracted flux of the corresponding column. The extracted spectra across the time series are then cross-correlated with the first spectrum of the observations, to mitigate possible shifts across the dispersion axis. All spectra are resampled to a common wavelength grid. For wavelength calibration, we used the results of the JWST calibration pipeline from the \texttt{extract2dstep.fits} file.

\subsubsection{Extracting and Fitting Lightcurves from the \texttt{Tiberius} Reduction} \label{sec:eurekafit}

To fit the light curves, we used the fitter provided by Stage 5 of \texttt{Eureka!} \citep[v1.2,][]{Bell2022}. For this, we first converted our extracted light curve to the \texttt{Eureka!} S3 format. We binned the spectra to a resolution of $R=100$, matching the binning scheme of the \texttt{Eureka!} extraction, with the exception of the two bluest spectral bins (as the \texttt{Tiberius} wavelength solution does not extend to these wavelengths). In the binned light curves, we perform five iterations of sigma clipping, masking $7\sigma$ outliers from the running median of a 31 data point box-car filter.

To obtain the eclipse spectrum, we fit data from all observed sectors, masking the primary transit of \ltt{}. We model the data with an astrophysical and a systematics model, which are applied multiplicatively.  The astrophysical model includes a \texttt{batman} \citep{Kreidberg2015} eclipse model and two sinusoids (as described above in Sec. \ref{sec:eurekafit}) to model the phase variations due to the flux emitted by the planet. 

The analytic systematics model contains only a first-order polynomial in time. In addition, we found that the light curve shows short-timescale correlated noise, which might be attributed to stellar granulation~\citep{Radica2024,Coulombe2025}. Analogous to~\citet{Coulombe2025}, we use a Gaussian Process (GP) to describe the statistic behavior of this granulation. For this, we use the \texttt{celerite}~\citep{celerite} python package and a Matérn-$3/2$ kernel (the only kernel exposed in \texttt{Eureka!} for \texttt{celerite} GPs), fitting for the amplitude and timescale of the signal. 

We fit the broadband light curves separately for NRS1 and NRS2, as the time dependence of the flux is much stronger for NRS1. Free parameters for the planet's period and time of transit mid-point were given Gaussian priors based on the values reported by \citet{Saha2025}. We fixed the orbital inclination, semi-major axis, eccentricity, argument of periastron, and transit depth to the published values in \citet{Saha2025}. We freely fit for the amplitudes of the sinusoids, offset and slope of the first-order polynomial, amplitude and timescale of the stellar granulation, and an additional factor to scale the data uncertainties. In the spectroscopic light curves, we fixed the period and time of transit midpoint to the best-fit values of the NRS2 broadband fit. The GP models from the NRS1 and NRS2 broadband fits were respectively scaled for each wavelength bin with one free parameter, using the \texttt{COMMONMODE} function of \texttt{Eureka!}. This assumes that the stellar granulation contribution is wavelength-independent. However, we chose to use the GP models of the respective detectors, as they might also capture detector-specific systematics, such as a possible exponential slope. Finally, we compared our final eclipse spectra to fits that did not account for stellar granulation. These typically agree within one sigma. 
We believe that the minor deviation in NRS1 may be due to the fact that we do not fit for an explicit exponential ramp term. In this case, the Gaussian processes account for the missing instrumental systematic. Overall, we find that the \texttt{Tiberius} data reduction agrees with the pure \texttt{Eureka!} data reduction within one sigma for most of the spectral bins. We noticed an offset of approximately half a standard deviation between our two reductions, which we attribute to the use of the entire phase curve in the \texttt{Tiberius} analysis.

\begin{figure}[h]
    \centering
    \includegraphics[width=0.95\textwidth]{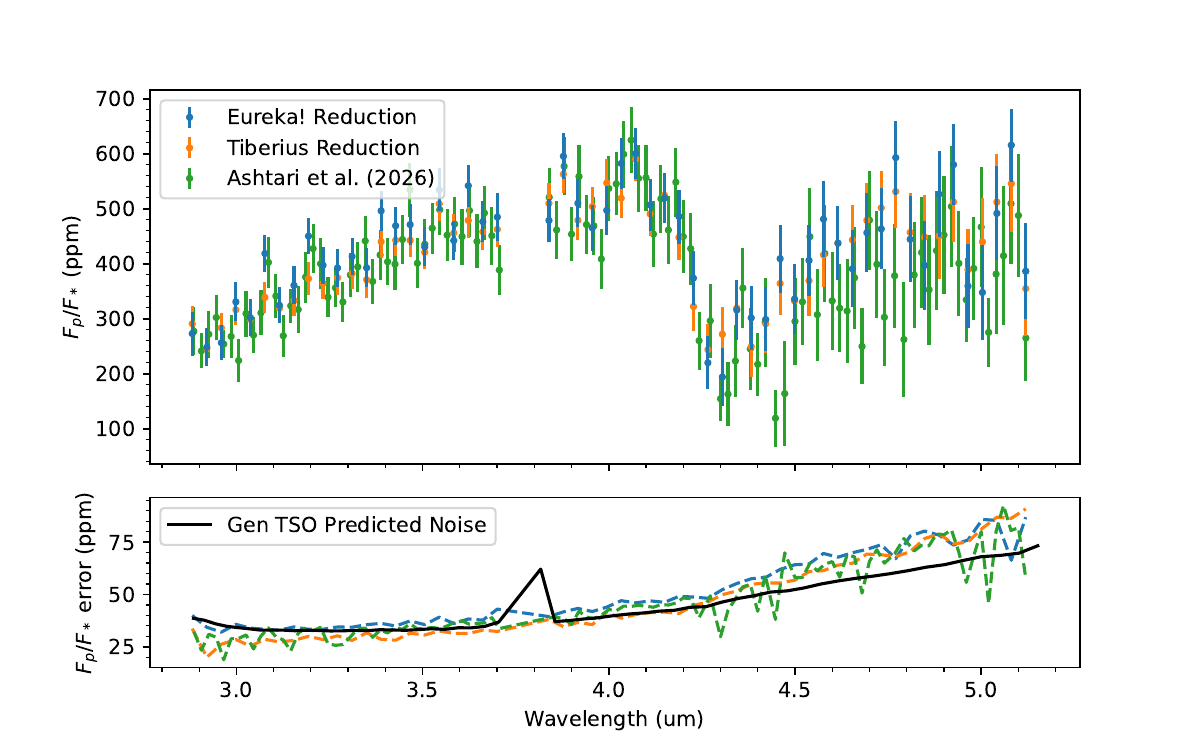}
    \caption{Dayside emission spectra from both our \texttt{Eureka!} and \texttt{Tiberius} reductions, as well as from \citet{Ashtari2025}. We find good agreement between \texttt{Eureka!} and \texttt{Tiberius}, and only slight deviations from \citet{Ashtari2025} at longer wavelengths. All three reach near-expected precision from \texttt{Gen-TSO} \citep{Cubillos2025} (with the \citet{Ashtari2025} precision scaled from that spectrum's slightly higher resolution).}
    \label{fig:ecl-spec}
\end{figure}


\begin{table}[h]
    \centering
    \begin{tabular}{lccc} \hline \hline
        Parameter & Prior & NRS1 Best Fit & NRS2 Best Fit \\ \hline
        
        Planet and Orbit Parameters & & & \\ 
         $F_p/F_*$ (ppm) & $\mathcal{U}(100, 5000)$ & $379^{+23.2}_{-23.7}$ & $452^{+19.2}_{-18.4}$ \\
         $R_p/R_*$ & 0.0435 & Fixed & Fixed \\
         $T_0$ (BMJD) & $\mathcal{N}(58353.715006,1.62\times10^{-4})$ & $58353.714940_{-1.5\times10^{-4}}^{+1.5\times10^{-4}}$ & $58353.714916_{-1.5\times10^{-4}}^{+1.5\times10^{-4}}$ \\
         $P_{\rm orb}$ (d) & $\mathcal{N}(0.792064182,1.16\times10^{-7})$ & $0.792064_{-8.6\times10^{-8}}^{+8.1\times10^{-8}}$ & $0.792064_{-7.8\times10^{-8}}^{+7.6\times10^{-8}}$ \\
         $i$ (\degree{}) & 76.55 & Fixed & Fixed \\
         $a/R_*$  & 3.929 & Fixed & Fixed \\
         $e$  & 0.0 & Fixed & Fixed \\
         $\omega$ (\degree{}) & 90 & Fixed & Fixed \\ \hline
         Systematics Parameters & & & \\ 
         $\alpha_0$ & $\mathcal{U}(0, 1)$ & $0.7755^{+0.04819}_{-0.04558}$ & $0.4642^{+0.01994}_{-0.01954}$ \\
         $\alpha_1$ & $\mathcal{U}(-1, 1)$ & $-0.1260^{+0.03281}_{-0.03502}$ & $-0.1104^{+0.01860}_{-0.01958}$ \\
         $c_0$ & $\mathcal{N}(1, 0.05)$ & $0.9999^{+2.2\times10^{-5}}_{-2.2\times10^{-5}}$ & $0.9998^{+1.8\times10^{-5}}_{-1.7\times10^{-5}}$ \\
         $c_1$ & $\mathcal{N}(0, 0.01)$ & ${-2.3\times10^{-3}}^{+3.1\times10^{-5}}_{-3.4\times10^{-5}}$ & ${-5.7\times10^{-5}}^{-2.1\times10^{-5}}_{-2.2\times10^{-5}}$ \\
         $A$ & $\mathcal{U}(-30, -7.6)$ & $-20.06^{+0.2043}_{-0.1875}$ & $-20.48^{+0.1909}_{-0.2032}$ \\
         $m$ & $\mathcal{U}(-7.27, -2.67)$ & $-4.79^{+0.239}_{-0.230}$ & $-5.52^{+0.2797}_{-0.2501}$ \\ \hline
    \end{tabular}
    \caption{\texttt{Tiberius} white lightcurve fitting parameters. $\mathcal{U}(a,b)$ denotes a uniform distribution bounded by $a$ and $b$, and $\mathcal{N}(\mu, \sigma)$ denotes a normal distribution centered at $\mu$ and with standard deviation $\sigma$. $T_0$ and $P$ priors and fixed parameters taken from \citet{Saha2025}. Spectral lightcurve transit parameters were fixed to the white lightcurve fitted values.}
    \label{tab:lc_fit}
\end{table}


As seen in Fig. \ref{fig:ecl-spec} and \ref{fig:bright-spec}, \ltt{}'s emission spectrum shows clear molecular absorption features, deviating significantly from a blackbody. In order to identify the specific absorbers responsible for these features, we perform a suite of atmospheric retrievals on our final \texttt{Tiberius} R~$\sim100$ emission spectrum.

\section{Atmospheric Modeling}

\subsection{Retrievals}

To determine \ltt{}'s atmospheric composition, we investigate the presence of several potential gases. 
Observations of solar system planets and exoplanets have identified broad mass-metallicity trends showing an inverse relationship between planet mass and atmospheric metal enrichment \citep{Atreya2018, Welbanks2019, Lothringer2026}. As the majority of observed hot and ultra-hot atmospheres belong to Jupiter-mass planets, we should not expect to find the same proportions of chemical species in \ltt{}'s atmosphere as we do in Hot Jupiters. Rather, equilibrium chemistry models \citep{Moses2013a} predict significant amounts of \coo, \water{}, CO, OCS, and \sulfide{}, all of which have been previously detected in exoplanet atmospheres by \jwst{} observations \citep{Ahrer2023, Alderson2023, Rustamkulov2023, JWSTTransitingExoplanetCommunityEarlyReleaseScienceTeam2023, Feinstein2023, Fu2024, Barat2025}. 
We do not consider the presence of \soo{} on the disk-integrated dayside, as \ltt{}'s extreme dayside temperature and predicted high metallicity make it less likely to host significant amounts of \soo{} \citep{Crossfield2025}.
In addition to opacity contributions from these absorbers, we also include Rayleigh scattering from H$_2$ and He as well as H$_2$-H$_2$ and H$_2$-He collisionally induced absorption as continuum opacities. We additionally adopt the \forsterite{} reflected light model from \citet{Coulombe2025} as an extra flux contribution in our spectral synthesis method. This reflected light is the overwhelming contributor to \ltt{}'s flux at NIRISS's bluest wavelengths, but still contributes to the NIRSpec/G395H spectrum to the tune of $\sim50$ppm at $3.5\mu$m. 

To determine \ltt{}'s vertical thermal structure, we adopt and slightly modify the temperature-pressure scheme from \citet{Pelletier2021} and \citet{Coulombe2025}. We freely fit the temperature at each layer in the planet's atmosphere, with the resultant profile smoothed to avoid unphysically large temperature gradients between the layers. In \citet{Pelletier2021} and \citet{Coulombe2025}, both the strength of the smoothing and the number of layers in the atmosphere are optimized before the main suite of retrievals, to keep the retrievals computationally tractable. In contrast to these studies, we interpolated the coarse grid to a finer grid of 100 pressure layers between $10^{3}-10^{-8}$ bar to ensure the atmosphere model has sufficient pressure resolution to properly fit the observed spectrum. Pre-optimization of the smoothing parameter $\sigma_s$ and the number of temperature profile layers $N_T$ yielded $\sigma_s=250~\mathrm{K~dex}^{-2}$ and $N_T=15$, which keeps the temperature profile within the convective stability criterion from \citet{Parmentier2014} and \citet{Parmentier2015} (shown in Fig. \ref{fig:tp-compare}). 

As the choice of temperature-pressure profile prescription can significantly affect the retrieved abundances in any given atmospheric model, we additionally consider other profiles commonly used in exoplanet atmospheric analyses such as the physically constrained \citet{Guillot2010} or parametrized \citet{Madhusudhan2009} models. While we present the smoothed profile results in our main analysis, we discuss the use of these other profiles (and their effects on \ltt{}'s atmosphere) in Appendix \ref{sec:tp-discuss}. 

All spectral models in our retrievals were calculated at R=1000, and all retrievals were run using \texttt{pyMultiNest} \citep{Feroz2009, Buchner2014} with 1000 live points. We fix stellar parameters in the retrieval to their literature values \citep{Saha2025}, and place Gaussian priors on the planet's mass, radius, and an offset between the NRS1 and NRS2 detectors. All other parameters were sampled from uniform priors. A full description of model parameters, their prior ranges, and their best-fit values is given in Table \ref{tab:retr_params}. 

To properly detect gaseous absorbers in \ltt{}'s atmosphere, we follow standard retrieval frameworks as previously described in 
\citet{Miller-Ricci2009, Benneke2013}. We first conduct a retrieval including all relevant absorbers, and then conduct retrievals removing each absorber in turn, noting the Bayesian evidence estimates $Z_i$ for each run. By taking the ratio of evidence estimates $K=Z_0/Z_i$, we find the Bayes factor for the inclusion of each absorber $i$. As presented in \citet{Benneke2013, Trotta2008}, ``weak evidence'' for an absorber corresponds to $K\in[2.9,12)$, ``moderate evidence'' corresponds to $K\in[12, 150)$, and ``strong evidence'' corresponds to $K\geq150$. 
A summary of these leave-one-out retrieval results is shown in Table \ref{tab:free_chem}. We find strong evidence for \coo{} (Bayes Factor $4.4\times10^8$ and $\log_{10}\mathrm{VMR}=-6.3^{+2.2}_{-0.7}$) and moderate evidence for \water{} (Bayes Factor 122 and $\log_{10}\mathrm{VMR}=-4.7^{+2.5}_{-0.7}$), but no evidence for CO, OCS, or \sulfide{}. The lack of statistical evidence for CO \citep[in contrast to ][]{Ashtari2025} may be a result of contamination by OCS in our model, which also has absorption features overlapping those of CO at $\sim5\mu$m. To disentagle these, we ran an additional retrieval omitting both CO and OCS, and compared it to the CO-only retrieval. This also showed no evidence in favor of the presence of CO. As seen in Fig. \ref{fig:ecl-spec}, the emission spectrum from \citet{Ashtari2025} appears slightly deeper in the reddest NRS2 wavelengths than ours, which may drive the significance of CO in their analysis. We struggle to attribute this to any specific systematic or astrophysical source, although \citet{Ashtari2025} did not include a GP in their lightcurve detrending, and also did not fit for any instrumental offsets. While we are heartened by the close agreement of our reduction and lightcurve fitting, we note these differences and suggest they may be responsible for any discrepancy in our spectra.

In addition to our retrievals aimed at identifying specific gases, we also conduct equilibrium-chemistry retrievals to measure 
the planet's atmospheric metallicity and C/O. 
In order to model \ltt{}'s atmospheric equilibrium chemistry, we use the \texttt{easyCHEM} package \citep{Lei2025} tied into our \texttt{petitRADTRANS} retrieval framework. 
We place uniform priors on the planet's metallicity and C/O, ranging from $\mathrm{[Fe/H]\in[-1, 3]}$ and $\mathrm{C/O\in[0.1, 1.6]}$, allowing for a broad exploration of potential atmospheric compositions As seen in Table \ref{tab:retr_params}, we find \ltt{} to have high metallicity ([Fe/H]=$1.76^{+0.35}_{-0.27}$, or $58\times$Solar, ranging from $\sim30-130\times$Solar) and broadly stellar C/O=$0.45^{+0.16}_{-0.22}$ \citep[within $1\sigma$ of the measured stellar value of $0.6\pm0.15$,][]{Kolecki2022}. 
We note that the retrieved abundances and metallicity are strongly dependent on the retrieved thermal structure, as discussed in Appendix \ref{sec:tp-discuss}.

\begin{table}[h]
    \centering
    \begin{tabular}{lcc} \hline \hline
        Parameter & Prior & Posterior \\ \hline        
        Free Chemistry Retrievals & & \\
        Planet Radius (\rearth{}) & $\mathcal{N}(4.77, 0.08)$ & $4.76^{+0.09}_{-0.09}$ \\
        Planet Mass (\mearth{}) & $\mathcal{N}(29.56, 0.777)$ & $29.69^{+0.72}_{-0.77}$ \\
        \coo{} & $\mathcal{U}(-10, 0)$ & $-6.3^{+2.2}_{-0.7}$ \\
        \water{} & $\mathcal{U}(-10, 0)$ & $-4.7^{+2.5}_{-0.7}$ \\
        CO & $\mathcal{U}(-10, 0)$ & $-7.2^{+2.3}_{-2.5}$ \\
        \sulfide{} & $\mathcal{U}(-10, 0)$ & $-7.8^{+2.4}_{-2.2}$ \\
        OCS & $\mathcal{U}(-10, 0)$ & $-8.5^{+1.3}_{-1.8}$ \\ 
        NRS2 Offset (ppm) & $\mathcal{N}(0, 100)$ & $0^{+27}_{-28}$ \\ \hline
        Equilibrium Chemistry Retrievals & & \\
        Planet Radius (\rearth{}) & $\mathcal{N}(4.77, 0.08)$ & $4.76^{+0.10}_{-0.09}$ \\
        Planet Mass (\mearth{}) & $\mathcal{N}(29.56, 0.777)$ & $29.61^{+0.79}_{-0.77}$ \\ 
        
        [Fe/H] & $\mathcal{U}(-1, 3)$ & $1.76^{+0.35}_{-0.27}$ \\
        C/O & $\mathcal{U}(0.1, 1.6)$ & $0.45^{+0.16}_{-0.22}$ \\ 
        NRS2 Offset (ppm) & $\mathcal{N}(0, 100)$ & $-22^{+17}_{-17}$ \\ \hline

    \end{tabular}
    \caption{Prior ranges and posterior values of our full free chemistry and equilibrium chemistry retrievals. $\mathcal{U}(a,b)$ denotes a uniform distribution bounded by $a$ and $b$, and $\mathcal{N}(\mu, \sigma)$ denotes a normal distribution centered at $\mu$ with standard deviation $\sigma$. Molecular abundance priors are given in $\log_{10}$ mass mixing ratios, and posteriors given as $\log_{10}$ volume mixing ratios ($16^{\mathrm{th}}$, $50^{\mathrm{th}}$, and $84^{\mathrm{th}}$).}
    \label{tab:retr_params}
\end{table}

\begin{table}[h]
    \centering
    \begin{tabular}{lcccr} \hline \hline
    Model & $\Delta \ln$Z & Bayes Factor & Opacity Ref.\\ \hline
        
        Full Model: & & & \\
        \coo{}, \water{}, OCS, CO, \sulfide{} & --- & --- & ---\\ \hline
        No \coo{}           &  19.9 & $4.4\times10^8$ & \citet{Yurchenko2020}\\
        No \water{}         &  4.8  & 122 & \citet{Polyansky2018} \\
        No CO               &  0 & --- & \citet{Rothman2010} \\
        No OCS              &  0.2  & --- & \citet{Owens2024} \\
        No \sulfide{}       &  -0.4 & --- & \citet{Azzam2016} \\ \hline
    \end{tabular}
    \caption{Summary of free chemistry retrievals. Our retrieval framework allows for the statistical validation of individual absorbers, and we find strong evidence for \coo{} and moderate evidence for \water{}, but no evidence for CO, OCS, or \sulfide{}.}
    \label{tab:free_chem}
\end{table}

\begin{figure}[h]
    \centering
    \includegraphics[width=0.95\linewidth]{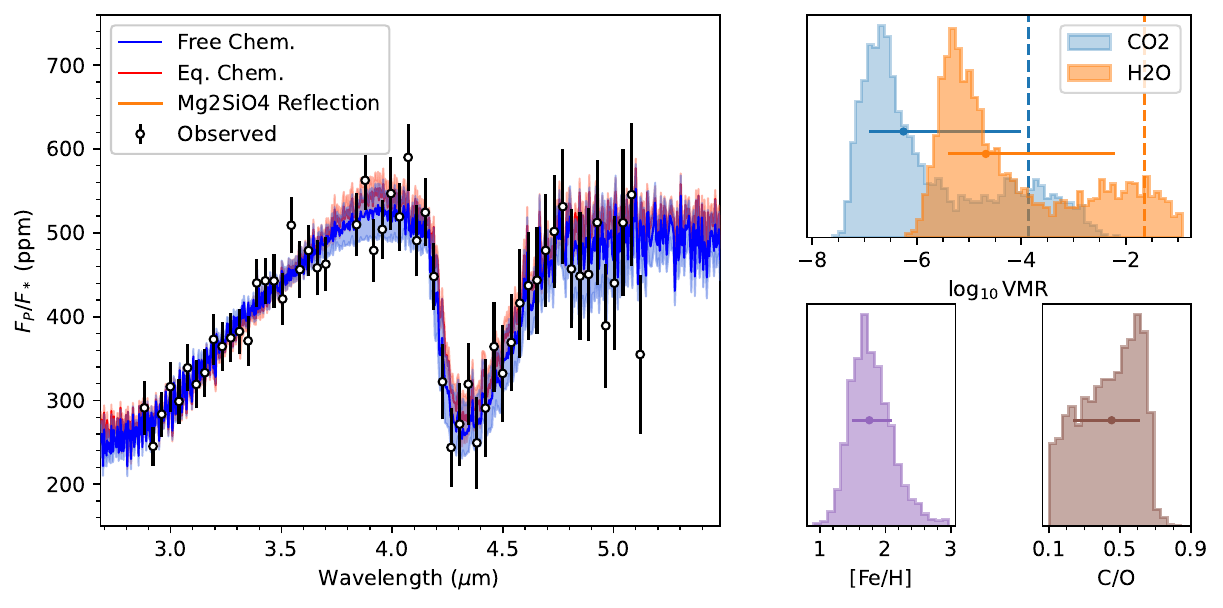}
    \caption{\textit{Left:} The observed emission spectrum of \ltt{} at $R\sim100$, showing best-fit models and 1$\sigma$ contours for the free (blue) and equilibrium chemistry (red) retrievals. \textit{Top Right: } Posteriors for \coo{} and \water{} in our free chemistry model. Median values and $\pm1\sigma$ intervals shown as error bars, and dashed lines show the abundances calculated from our best-fit equilibrium chemistry model. \textit{Bottom Right: } [Fe/H] and C/O posteriors from the equilibrium chemistry retrievals. Median values and $\pm1\sigma$ intervals shown as error bars. Retrieved temperature profiles are shown in Fig. \ref{fig:tp-compare}.}
    \label{fig:free-summary}
\end{figure}


\subsection{Abundances and Atmospheric Metallicity}
\label{sec:abuns}
\begin{figure}[h]
    \centering
    \includegraphics[width=0.75\linewidth]{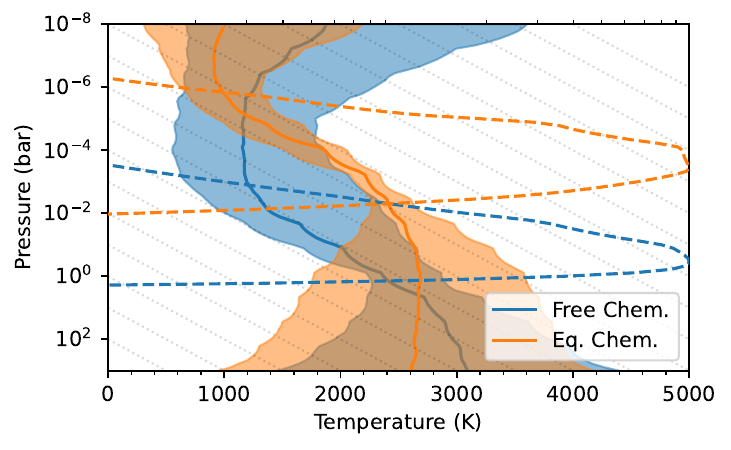}
    \caption{Thermal profile comparisons between our free and equilibrium chemistry retrievals. Our smoothed thermal profiles are consistent with the convective stability criteria from \citet{Parmentier2014} and \citet{Parmentier2015}, shown as the dotted lines.}
    \label{fig:tp-compare}
\end{figure}

With both free and equilibrium chemistry retrievals in hand, we can consider whether the retrieved free chemistry abundances are consistent with those predicted from our best-fit equilibrium chemistry parameters. As seen in Table \ref{tab:retr_params} and the upper-right panel of Fig. \ref{fig:free-summary}, we find broad posterior constraints on \dioxide{} and \water{}. Our posteriors show a large peak at low abundances and a smaller (yet significant) peak at higher abundances. Interestingly, the high-abundance peak coincides nearly exactly with the predicted abundances of \dioxide{} and \water{} as calculated from our $\sim58\times$Solar equilibrium chemistry retrieval ($\log_{10}$\dioxide{}$=-3.9$ and $\log_{10}$\water{}$=-1.6$), as seen in Fig. \ref{fig:free-summary}. Taking the measured \dioxide{} abundance as-is, we find that this corresponds to $\sim12$ times the \dioxide{} abundance of a Solar metallicity atmosphere (assuming our measured C/O=0.45). This lower abundance solution also corresponds to deeper photospheres, as seen in the spectral contribution functions plotted in Fig. \ref{fig:tp-compare}. Conversely, the higher metallicity equilibrium chemistry retrievals probe lower($\sim10^{2}-10^3$ bar) pressures. 

\citet{Ashtari2025} retrieve volume mixing ratios $\log_{10}$\dioxide{}$=-4.67^{+0.85}_{-1.05}$ and $\log_{10}$\water{}$=-4.15^{+0.81}_{-1.01}$ on \ltt{}'s dayside, larger than our median values but within the upper limits of our abundance posteriors. 
\citet{Coulombe2025} find a dayside volume mixing ratio for \water{} of $\log_{10}$\water{}$=-5.04^{+0.25}_{-0.26}$ from their free chemistry and $\log_{10}$\water{}$=-4.68^{+0.37}_{-0.30}$ from their equilibrium chemistry retrievals. The more precise NIRISS constraints (where multiple water absorption bands are observable) are expected, as we only observe a partial, contaminated feature in the NIRSpec bandpass. We note that the \water{} abundances are consistent despite our NIRSpec data not totally covering uncontaminated \water{} features, while we find a discrepant \dioxide{} abundance even though we have full coverage of the \dioxide{} feature. \citet{Ashtari2025} do not incorporate silicate reflection in their models, and our inclusion of this extra flux may lead to lower \dioxide{} abundances overall. That this does not seem to affect the \water{} abundance significantly is puzzling, although again we note that the \water{} absorption feature is incompletely covered by our observations. Perhaps this lower \water{} abundance is due to high-temperature dissociation. However, observational evidence for the dissociated products (such as the hydroxyl radical, OH) is slim for \ltt{}, with \citet{Zhou2025} failing to detect OH in \ltt{}'s atmosphere with the near-infrared grisms on HST/WFC3. Future observations of \ltt{}, including longer-wavelength \jwst{}/MIRI data, may be able to harmonize our discordant results.

Within the pressure levels probed by our observations, we tightly constrain \ltt{}'s temperature structure with our equilibrium chemistry retrievals, and somewhat loosely constrain it with our free retrievals. We find no evidence of thermal inversions in our data, and our smoothing prescription keeps our retrieved thermal profiles within the convective stability criteria from \citet{Parmentier2014} and \citet{Parmentier2015}. A comparison of the best-fit TP profiles and their $1\sigma$ contours is shown in Fig. \ref{fig:tp-compare}. The full posteriors for our free and equilbrium chemistry retrievals (including those incorporating the NIRISS data from \citet{Coulombe2025}, described in Appendix \ref{sec:combined}), are shown in Fig. \ref{fig:full-corner} and \ref{fig:eqchem-corner}.

\section{Implications for Hot Neptune Formation and Evolution}

\ltt{} provides a unique endpoint to exo-Neptune evolution, and a rare view into the population of mature Neptune desert planets. 
For planets like \ltt{}, two main formation and evolutionary pathways exist: 
These planets may be born as Neptune-mass planets and (mostly) maintain their masses as they migrate to shorter orbits, or they may form like Hot Jupiters and lose most of their masses to atmospheric loss processes in conjunction with drastic migration.

Interior structure models of planets in and around the Neptune desert indicate that these generally have small cores \citep[$\lesssim 20 M_\oplus$, corresponding to planets which did not undergo runaway gas accretion,][]{Thomas2025} and small envelope mass fractions \citep[$f_{env} \lesssim 0.1$,][]{Doyle2025}. Larger planets at sufficiently short orbits ($P<3.5$ d) generally have $f_{env}$ consistent with zero (implying the loss of a small initial atmosphere) even at higher masses ($M_p\sim70 M_\oplus$), while those at longer orbits can hold on to significant fractions of their atmosphere \citep[$f_{env}\sim0.6$,][]{Doyle2025}. Several Neptune desert denizens have been identified with what appear to be primordial masses, such as TOI-2196~b \citep{Persson2022} and TOI-5800~b \citep{Jenkins2025}. Photoevaporative modeling of TOI-2196~b indicates that it may only have lost less than an Earth mass of gas over its lifetime, although this accounts for perhaps 90\% of its atmosphere \citep{Persson2022}. TOI-5800~b \citep{Jenkins2025} is an especially intriguing example, as it appears to be undergoing high-eccentricity migration, moving from its current position on the border of the Neptune desert into the desert's interior. Additionally, this migration crosses the desert's lower boundary, in contrast to models predicting that photoevaporative processes would be the major shaper of this boundary \citep{Owen2018}. 
\citet{Jenkins2025} model TOI-5800~b's composition and historical photoevaporation to show that any primordial H/He-dominated atmosphere (less than 1\% of its total mass) on TOI-5800~b would not be stable to photoevaporation, but would have been lost within 10 Myr (although higher metallicity atmospheres would be lost more slowly). For sub-Neptunes in and near the desert \citep[which is primarily a feature of exoplanet mass-radius space,][]{Mazeh2016}, these planets likely do not lose a major part of their total mass to photoevaporation, even if what they do lose represents most of their atmospheres and significantly shrinks their radii.

Broad mass-metallicity trends place \ltt{} alongside the Solar System ice giants \citep{Welbanks2019, Lothringer2026}, although some of its properties may be less consistent with other theoretical models of exoplanet atmospheres and composition.
With a nonzero envelope mass fraction \citep[as evidenced by both atmospheric observations and estimates of $0.09^{+0.027}_{-0.029}$ and $0.067\pm0.029$ from][respectively]{Jenkins2020, FernandezFernandez2024} and large core mass of $M_{c}=27.3\pm1.1 M_\oplus$ \citep{FernandezFernandez2024}, \ltt{} sits at the upper end of the envelope fraction models from \citet[][$f_{env}=0.0^{+0.1}_{-0.0}$]{Doyle2025} and core mass fraction distributions from \citet[][$M_c\sim10-30M_\oplus$]{Thomas2025}.
While hot natal Neptunes may typically form with smaller cores and evolve to have smaller residual atmospheres than \ltt{}, \ltt{} is consistent with a primordial exo-Neptune-like mass and atmosphere. 

Alternatively, Neptune desert planets may form as proto-Hot Jupiters. Suggestive evidence for this comes not just from the planets, but also their stars. \citet{Vissapragada2025} show that Neptune desert and ridge planets have significantly elevated host star metallicities ([Fe/H]~$=0.25$) compared to Neptune-sized planets at longer orbits ([Fe/H]~$=0.1$) implying that these systems may represent distinct populations \citep[in line with dynamical evidence that Neptune systems differ between short and long periods,][]{Correia2020, Bourrier2023}. These measurements are much closer to the Hot Jupiters, which also have significant super-Solar metallicities ([Fe/H]~$=0.22$), compared to all smaller planets \citep[$\mathrm{[Fe/H]~<0.1}$,][]{Vissapragada2025}. LTT~9779 has a stellar metallicity of $0.25\pm0.04$ \citep{Jenkins2020}, solidly in this elevated host star metallicity population covering both desert and ridge planets and Hot Jupiters. 
While host metallicity alone does not prove \ltt{} and planets like it must be one outcome of Hot Jupiter formation, systems like LTT~9779 are more similar to these Hot Jupiters than their longer period Neptune-mass cousins.

If many Neptune desert planets are born like Hot Jupiters, then how do they lose most of their mass?
With a core mass of $27.3~M_E$ \citep{FernandezFernandez2024}, \ltt{} is large enough for runaway gas accretion at most locations in its natal disk \citep{Piso2015}. 
If the planet underwent photoevaporation, LTT~9779 must have been significantly less energetic than similar Sun-like stars or else \ltt{} would have lost all of its atmosphere \citep{FernandezFernandez2024}. While \citet{FernandezFernandez2024} can reproduce a current-day \ltt{} with this lower XUV flux, they also predict a current mass loss rate $\sim3-30\times$ larger than observationally constrained by \citet{Vissapragada2024}. As the loss of lighter H/He would have enhanced \ltt{}'s atmospheric metallicity and lowered its mass loss rate, photoevaporation becomes even less efficient at removing enough atmosphere to produce \ltt{}. Of course, if \ltt{} was born like other cooler Neptunes (and thus never had a larger, lower metallicity atmosphere to lose), this discrepancy is moot.

Tidal heating may inflate young planets and blow off their atmospheres \`a la TOI-849~b \citep{Armstrong2020}. However, modeling from \citet{Vick2019} shows that the high-eccentricity migration which would deliver a planet to the orbital radii needed to produce these heating events would place it within the Roche limit for a Jupiter-mass planet orbiting LTT~9779. 
Roche lobe overflow may have several manifestations, where the planetary angular momentum is either maintained or lost by mass transfer onto the star \citep{Hallatt2025, Hallatt2026b}, and the ``lossy'' case provides several observational tests which can distinguish it from standard Roche lobe overflow and high-eccentricity migration \citep{Hallatt2026b}. ``Lossy'' Roche lobe overflow requires sufficiently high atmospheric metallicity ([Fe/H]$>1.4$, consistent with our measured metallicity of [Fe/H]=1.76 for \ltt{}), and may also result in measurable tidal orbital decay of $\sim0.5$ms/yr \citep{Hallatt2025}. Notably, ``lossy'' Roche lobe overflow should also align planetary system spin-orbit angles, so Rossiter-McLaughlin observations of these systems should show low orbital obliquity \citep{Hallatt2026b}. If these planets are observed to have significant spin-orbit misalignment, this could be evidence of high-eccentricity migration, although misaligned outer companions could also re-excite an inner planet's obliquity \citep{Hallatt2026b}.

Does \ltt{} represent a stripped Hot Jupiter rather than a lifelong Neptune? Further observations would help distinguish between these cases. Obliquity measurements using the Rossiter-McLaughlin measurement could determine the (mis)alignment of the planet's orbit as suggested by \citet{Hallatt2025} and \citet{Hallatt2026b}, although the star's low rotation rate complicates the interpretation of such data, especially without good knowledge of the stellar orbital inclination. \textit{Gaia} astrometric data may reveal the presence of exterior companions \citep[as in cases like HD~73344,][]{Zhang2025}, which could explain any residual orbital obliquity in the absence of high-eccentricity migration. More complete measurements of the planet's atmosphere could also give stronger constraints, especially if these indicate higher total metallicity than we measure here. Other similar desert planets are currently also under observation to search for evidence of their previous lives as Hot Jupiters (Roy et al., in prep). Currently, we are only left with suggestions, and avenues down which to continue our pursuit of understanding for enigmatic planets in and around the Neptune desert.

\section{Conclusions}


The dayside emission spectrum of \ltt{} contains strong molecular absorption features, attributable to \dioxide{} (with an abundance of $\mathrm{\log_{10}VMR}=-6.3^{+2.2}_{-0.7}$) and showing evidence of \water{} absorption (with an abundance of $\mathrm{\log_{10}VMR}=-4.7^{+2.5}_{-0.7}$). \ltt{}'s atmosphere has significant metallicity ([Fe/H]~$=1.76^{+0.35}_{-0.27}$), and broadly stellar C/O~$=0.45^{+0.16}_{-0.22}$. Our results confirm previous ground- and space-based observations which indicated \ltt{} had atmospheric carbon-bearing absorbers and high atmospheric metallicity. Unlike some previous work, we are not sensitive to the aerosols thought to be responsible for \ltt{}'s high albedo, although future observations with \jwst{}/MIRI may be able to spectroscopically identify silicate species between $10-12\mu$m in \ltt{}'s mid-infrared atmospheric transmission or emission spectrum. 

As a consequence of our atmospheric characterization, we consider the formation and evolution of a planet like \ltt{}. While exoplanet mass-metallicity trends predict the formation of Neptune-mass planets with metallicities similar to that we measure for \ltt{}, they may typically form with smaller cores and have smaller atmospheres \citep{Doyle2025, Thomas2025}. Alternatively, planets like \ltt{} may form like Hot Jupiters, which then have their atmospheres stripped away by processes like Roche Lobe Overflow \citep{Hallatt2025, Hallatt2026b}. In the case of \ltt{}, photoevaporation does not appear to be sufficient to strip away most of a proto-Hot Jupiter's atmosphere given the host star's low activity, although this lower escape rate may also be consistent with the natal Neptune case \citep{FernandezFernandez2024, Vissapragada2024}. While elevated host star metallicity is suggestive of the similarities between Hot Jupiters and hot Neptune desert systems \citep{Vissapragada2025}, conclusive evidence for the migration processes associated with this drastic atmospheric loss may rely on orbital obliquity measurements \citep{Hallatt2025} and searches for outer companions \citep[a la][]{Zhang2025}. Future work, including both ground- and space-based observations, will hopefully distinguish between these scenarios for \ltt{} and other enigmatic hot Neptune desert planets.

\begin{acknowledgments}
This work is based on observations made with the NASA/ESA/CSA James Webb Space Telescope. The data were obtained from the Mikulski Archive for Space Telescopes at the Space Telescope Science Institute, which is operated by the Association of Universities for Research in Astronomy, Inc., under NASA contract NAS 5-03127 for JWST. Support for JWST program GO-3231 was provided by NASA through grant number JWST-GO-03231.001-A from the Space Telescope Science Institute, which is operated by the Association of Universities for Research in Astronomy, Inc., under NASA contract NAS 5-26555. A portion of this research was carried out at the Jet Propulsion Laboratory, California Institute of Technology, and was sponsored by the NASA Postdoctoral Program and the National Aeronautics and Space Administration (80NM0018D0004).

We thank Peter Gao, William Misener, Paul Molliere, Eva-Maria Ahrer, Duncan Christie, Lorena Acuna, Sophia Vaughan, and Louis-Philippe Coulombe for helpful discussions which improved the paper. T.D. acknowledges support from the McDonnell Center for the Space Sciences at Washington University in St. Louis.  JSJ gratefully acknowledges support by FONDECYT grant 1240738 and from the ANID BASAL project FB210003.
\end{acknowledgments}





%
\facilities{JWST (NIRISS, NIRSpec)}

\software{\texttt{Eureka!} \citep{Bell2022}, \texttt{petitRADTRANS} \citep{Molliere2019, Blain2024, Nasedkin2024}, \texttt{numpy} \citep{numpy}, \texttt{PyMultiNest} \citep{Feroz2009, Buchner2014}, \texttt{Dynesty} \citep{Speagle2020}}


\appendix

\section{Parametrized Thermal Profiles}
\label{sec:tp-discuss}

\begin{figure}[h]
    \centering
    \includegraphics[width=0.85\linewidth]{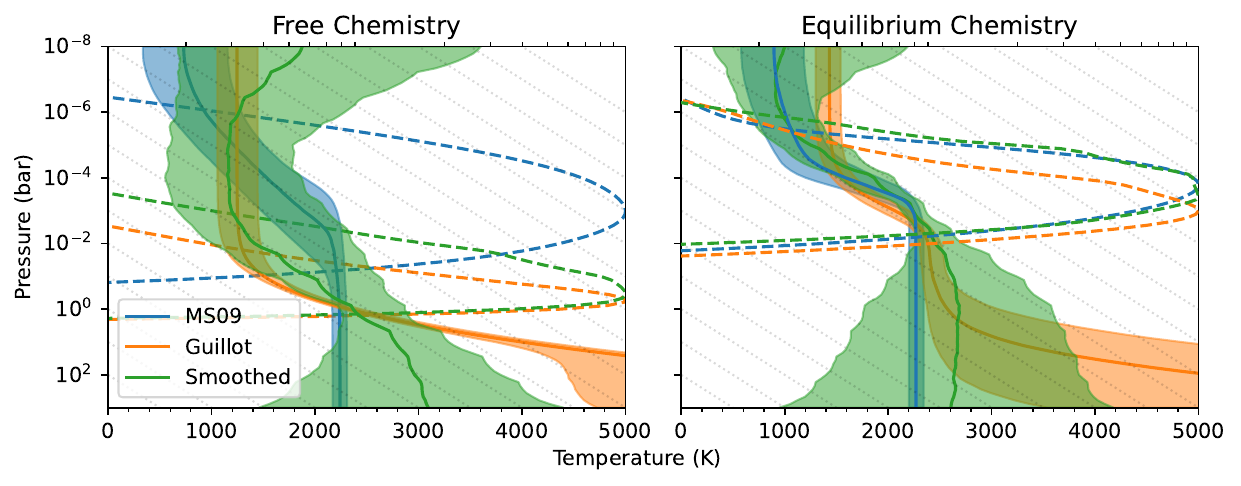}
    \caption{Comparisons of the \citet{Madhusudhan2009} (MS09), \citet{Guillot2010}, and freely-fit temperature profiles for our free and equilibrium chemistry retrievals. Best-fit profiles are shown with $1\sigma$ contours, the dashed lines show the respective spectral contribution functions, and the dotted lines show the convective stability criterion from \citet{Parmentier2014} and \citet{Parmentier2015}.}
    \label{fig:tp-compare-all}
\end{figure}

To compare to \citet{Ashtari2025}, we additionally consider two other common thermal profile parametrizations, from \citet{Guillot2010} and \citet{Madhusudhan2009}. As noted by \citet{Ashtari2025}, the \citet{Guillot2010} profile (although maintaining radiative equilibrium) may sometimes find temperature-pressure profiles that would be convectively unstable \citep{Parmentier2014, Parmentier2015}.  
These models, when calculated for highly-irradiated planets like \ltt{}, indicate that the adiabatic lapse rate in these atmospheres is close to 500~K/dex in pressure. This lapse rate is shown as the dotted lines in Fig. \ref{fig:tp-compare-all}, and we note that for the free chemistry case, the median \citet{Guillot2010} profile appears to be unstable, while in the equilibrium chemistry case, the median \citet{Madhusudhan2009} profile appears to be unstable. 


The retrieved abundances from these two prescriptions differ drastically. In the free chemistry case, using the \citet{Guillot2010} thermal profile finds volume mixing ratios $\log_{10}$\dioxide{}$=-6.9^{+0.3}_{-0.2}$ and $\log_{10}$\water{}$=-5.5^{+0.3}_{-0.2}$, while the \citet{Madhusudhan2009} profile finds volume mixing ratios $\log_{10}$\dioxide{}$=-4.0^{+0.9}_{-1.2}$ and $\log_{10}$\water{}$=-2.9^{+1.1}_{-1.3}$. The \citet{Guillot2010} posteriors overlap nearly exactly with the low-abundance peak in our retrievals presented in the main text, while the \citet{Madhusudhan2009} posteriors are not particularly constraining but are consistent with the results from \citet{Ashtari2025} within $2\sigma$. In the equilibrium chemistry case, the \citet{Guillot2010} profile finds [Fe/H]=$2.0^{+0.49}_{-0.35}$ and C/O=$0.69^{+0.07}_{-0.10}$, while the \citet{Madhusudhan2009} profile finds [Fe/H]=$1.69^{+0.3}_{-0.25}$ and C/O=$0.5^{+0.13}_{-0.17}$. The higher C/O found in the \citet{Guillot2010} results is interesting, but is broadly consistent with the host star, and the retrieved \citet{Guillot2010} and \citet{Madhusudhan2009} metallicities are consistent with both each other and the results presented in the main text to within $1\sigma$. Similarly to the smoothed profiles, we note the choice of free vs. equilibrium chemistry also results in differing photospheres as seen in Fig. \ref{fig:tp-compare-all}.

We present these results here for context, to compare to other analyses of this planet, and not to claim differing solutions for the ``true'' parameters of \ltt{}'s atmosphere. The \citet{Guillot2010} profile very tightly constrains the posteriors, yields some convectively unstable solutions, and runs the metallicity posterior up against the edge of the \texttt{petitRADTRANS} equlibrium chemistry grid, and so we do not expect it to properly model \ltt{}'s atmosphere in these retrievals. The \citet{Madhusudhan2009} profile is more flexible, which may explain why it fails to precisely constrain the abundances of absorbers in \ltt{}'s atmosphere. As a result, we leave the reader with the smoothed profile results presented in the main text of this work. 

\section{Combined NIRISS/NIRSpec Retrievals}
\label{sec:combined}
\begin{figure}[h!]
    \centering
        \includegraphics[width=0.95\linewidth]{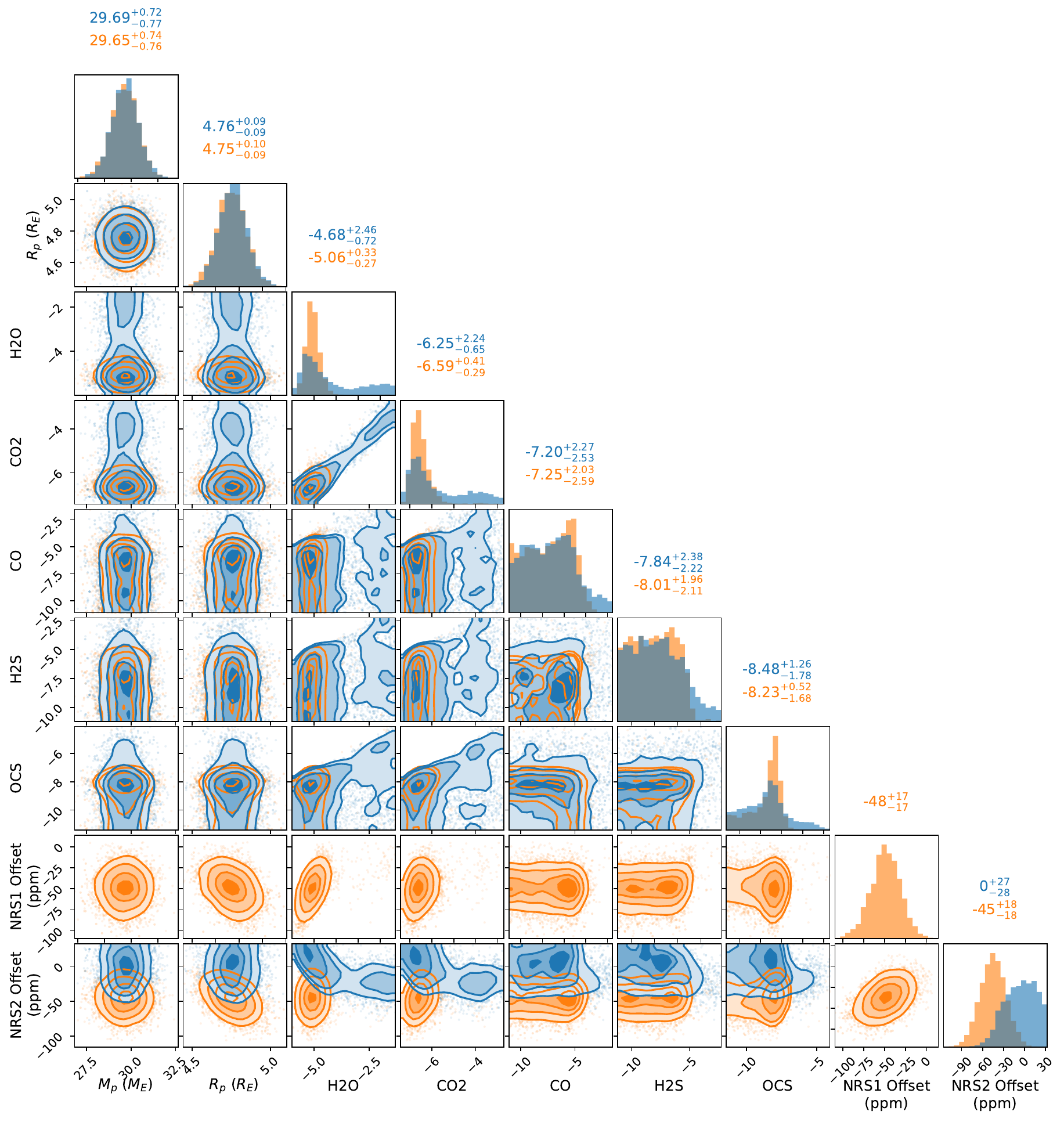}
    \caption{Posterior distributions and covariances for our full free chemistry retrieval. Results for the NIRSpec-only retrieval are shown in blue, and those including the NIRISS data in orange. Abundances are given in $\log_{10}$ volume mixing ratios. We omit the posteriors for the layer-by-layer temperature parameters, instead showing the T-P profiles with $1\sigma$ contours in Fig. \ref{fig:tp-compare}.}
    \label{fig:full-corner}
\end{figure}

\begin{figure}[h!]
    \centering
    \includegraphics[width=0.95\linewidth]{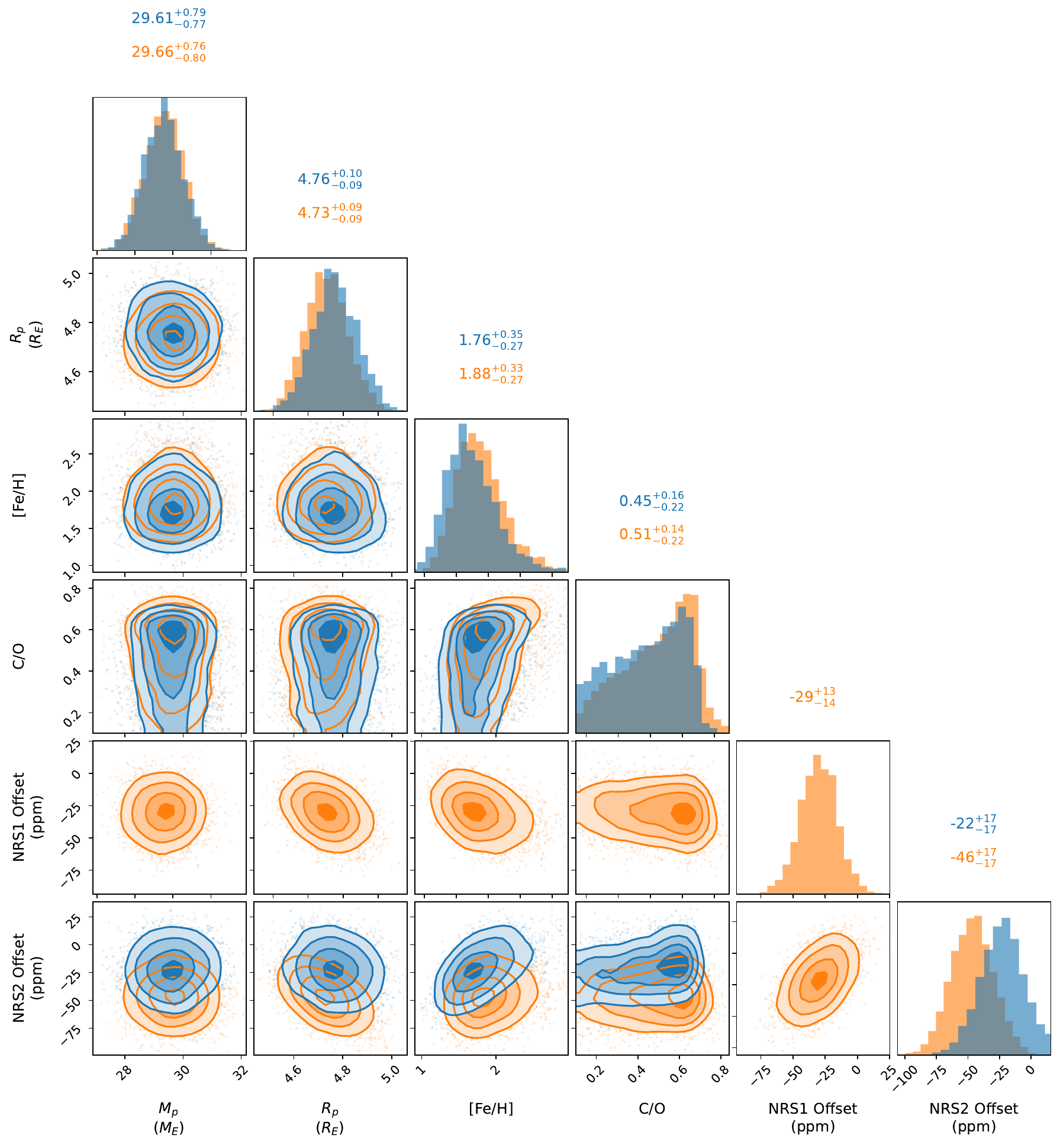}
    \caption{As in Fig. \ref{fig:full-corner}, but for our equilibrium chemistry retrieval.}
    \label{fig:eqchem-corner}
\end{figure}

With the availability of NIRISS eclipse spectroscopy from \citet{Coulombe2025}, we can also include these data in our retrieval framework to test how they affect the significance and precision of \ltt{}'s atmospheric abundances. To do this, we additionally fit for an offset in the NRS1 detector, as the reflected light dominates over the planet's thermal emission at wavelengths $<1\mu$m and should anchor the NIRISS data as shown in \citet[][]{Coulombe2025}. 
The addition of NIRISS data does not quite break the degeneracy between free and equlibrium chemistry we note in Sec. \ref{sec:abuns}. In the combined free chemistry retrievals, the \water{} and \dioxide{} posteriors tighten up to the larger low-abundance peak shown in the NIRSpec-only retrievals to give precise constraints on \dioxide{} ($\log_{10}\mathrm{VMR}=-6.6^{+0.4}_{-0.3}$) and \water{} ($\log_{10}\mathrm{VMR}=-5.1^{+0.4}_{-0.3}$). The combined equilibrium chemistry retrieval finds consistent [Fe/H]=$1.88^{+0.33}_{-0.27}$ and C/O=$0.51^{+0.14}_{-0.22}$ compared to the NIRSpec-only retrieval. We note that, in the NIRSpec-only free chemistry case, we find no significant offset is needed for the NRS2 data, while the combined dataset finds a -48 ppm offset in NRS1 and a -45 ppm offset in NRS2. In the equilibrium chemistry retrievals, we see significant offsets in both the NIRSpec-only (-22 ppm in NRS2) and combined cases (-29 ppm in NRS1 and -46 ppm in NRS2). The magnitude of the instrumental offset needed to fit the observed spectrum certainly could affect the retrieved abundances (by changing the depth of a particular feature compared to the blackbody-like emission of the planet), but we see no strong relationship between offset size and abundance or metallicity as shown in Fig. \ref{fig:full-corner} and \ref{fig:eqchem-corner}. Further observations of this system, from either ground or space, may help clarify these results.


\begin{figure}[h]
    \centering
    \includegraphics[width=0.95\linewidth]{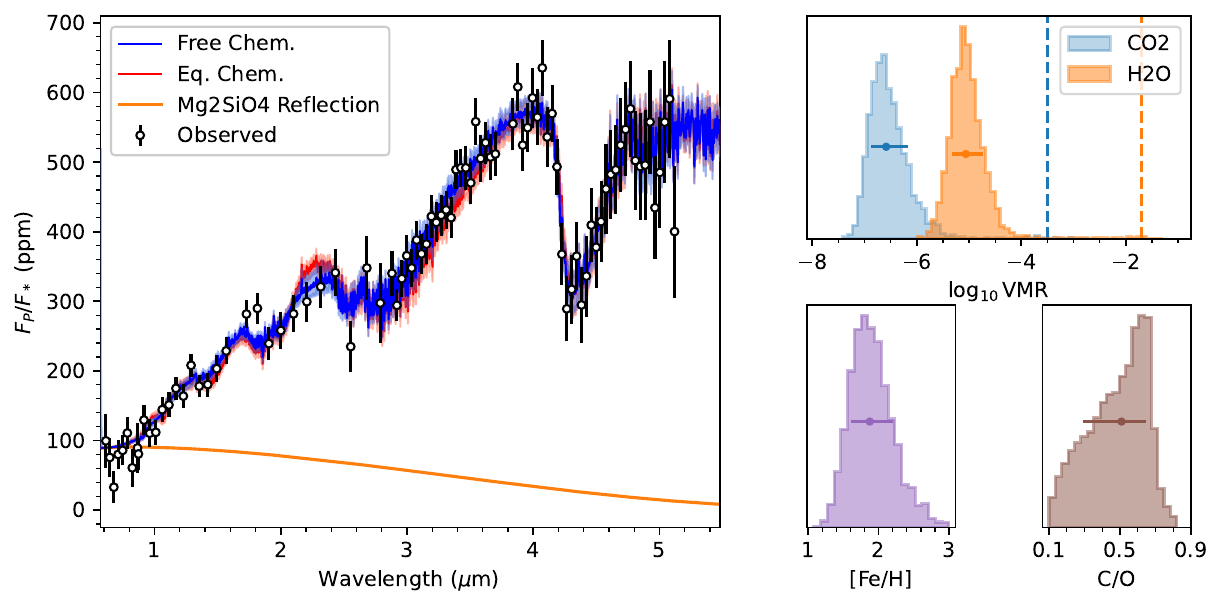}
    \caption{As Fig. \ref{fig:free-summary}, but including the NIRISS dayside eclipse spectrum from \citet{Coulombe2025}.}
    \label{fig:comb-full}
\end{figure}

\begin{figure}[h!]
    \centering
    \includegraphics[width=0.66\linewidth]{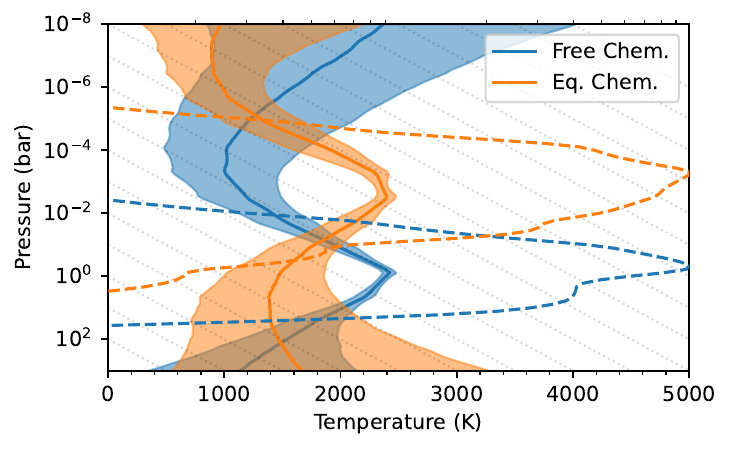}
    \caption{As Fig. \ref{fig:tp-compare}, but for the combined NIRISS+NIRSpec retrievals.}
    \label{fig:tp-compare-comb}
\end{figure}

\section{Auxiliary Plots}
\label{sec:aux-plots}

\begin{figure}[h!]
    \centering
    \includegraphics[width=0.85\linewidth]{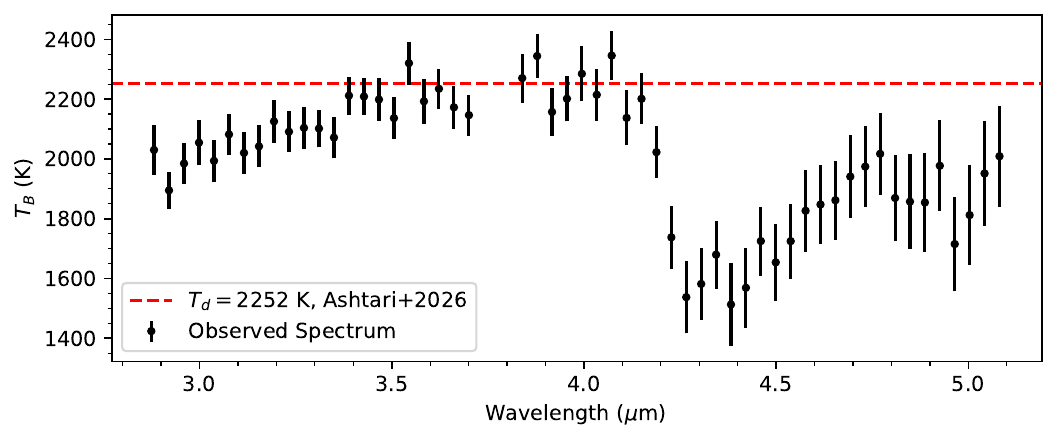}
    \caption{The observed brightness spectrum of \ltt{}, from our \texttt{Eureka!} reduction. The red dashed line shows the calculated dayside temperature from the phase curve analysis in \citet{Ashtari2025}. Our observed spectrum deviates from this temperature, implying the presence of significant absorbers in \ltt{}'s atmosphere.}
    \label{fig:bright-spec}
\end{figure}



\begin{figure}[h!]
    \centering
    \includegraphics[width=0.85\textwidth]{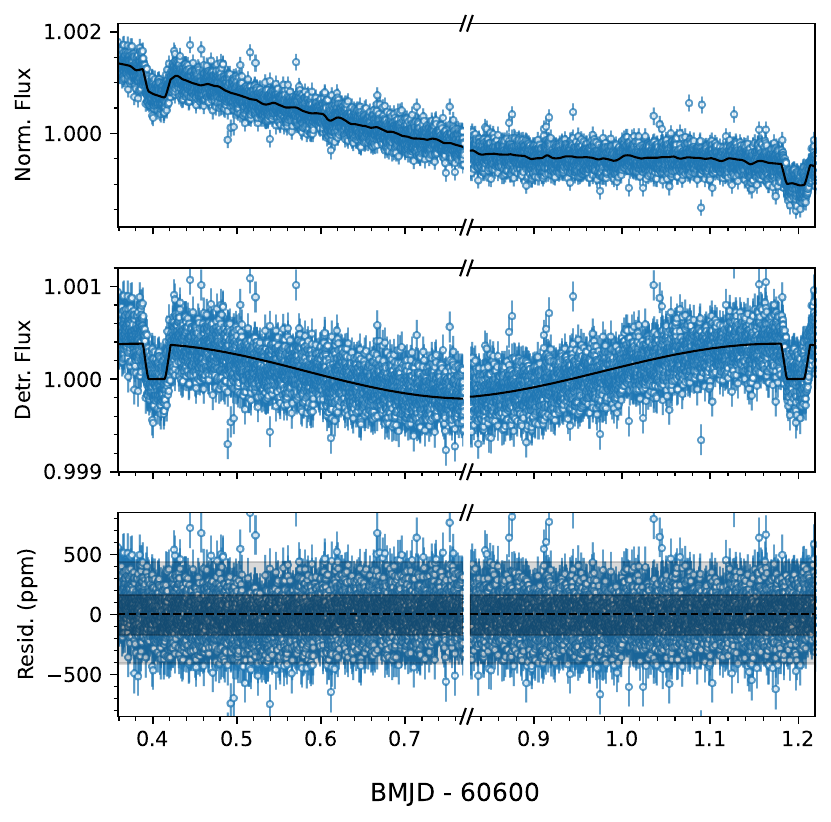}
    \caption{\texttt{Tiberius} NRS1 raw white lightcurve, detrended white lightcurve, and residuals.}
    \label{fig:NRS1-wlc}
\end{figure}

\begin{figure}[h!]
    \centering
    \includegraphics[width=0.85\textwidth]{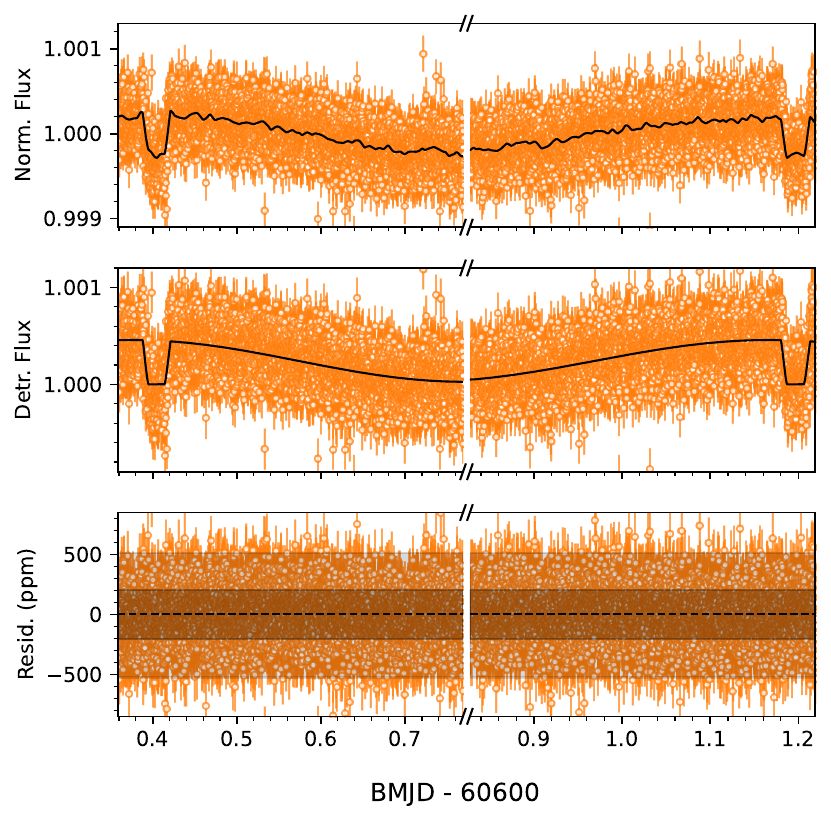}
    \caption{\texttt{Tiberius} NRS2 raw white lightcurve, detrended white lightcurve, and residuals.}
    \label{fig:NRS2-wlc}
\end{figure}

\begin{figure}[h!]
    \centering
    \subfloat{\includegraphics[width=0.45\textwidth]{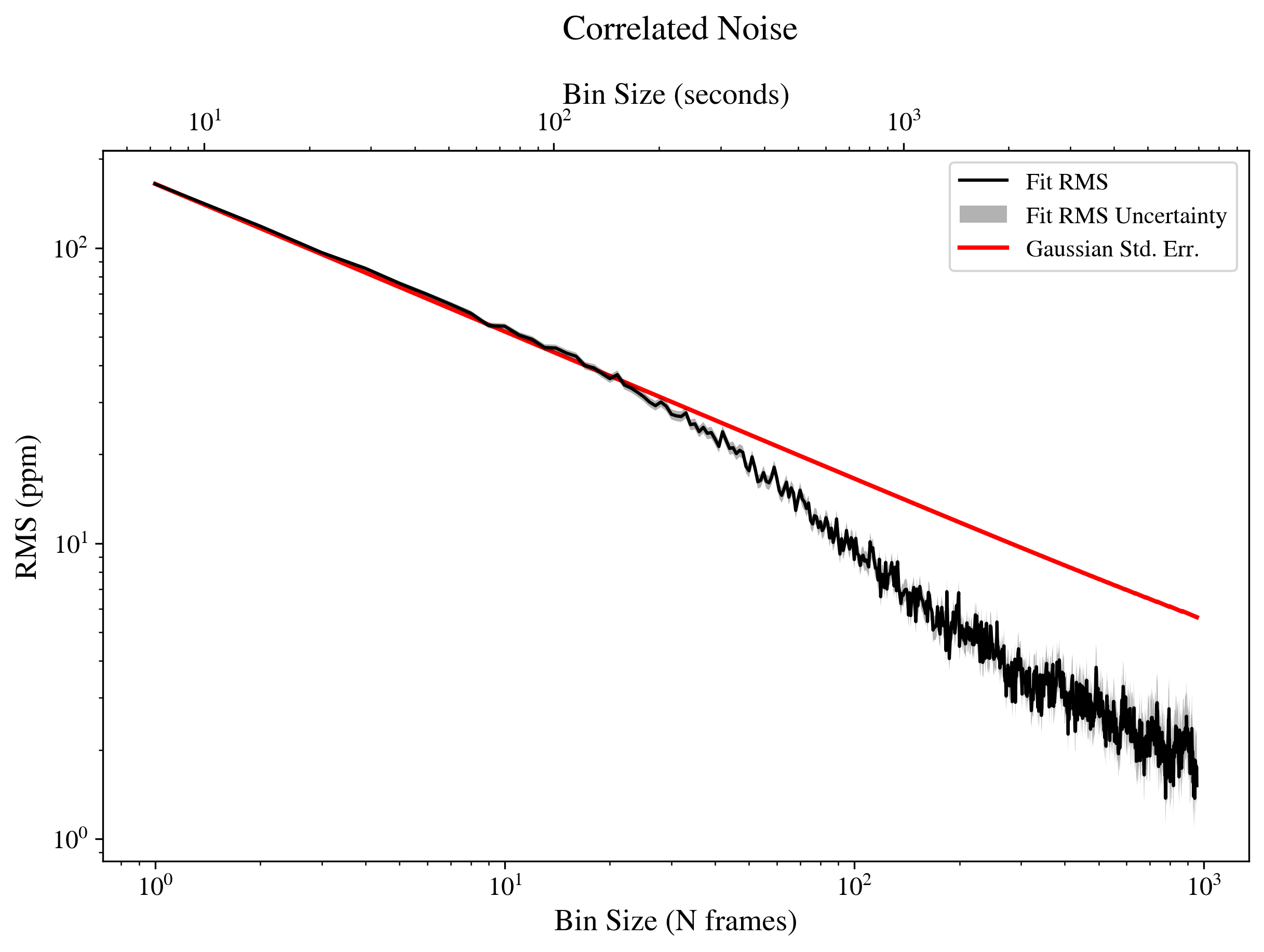}}
    \subfloat{\includegraphics[width=0.45\textwidth]{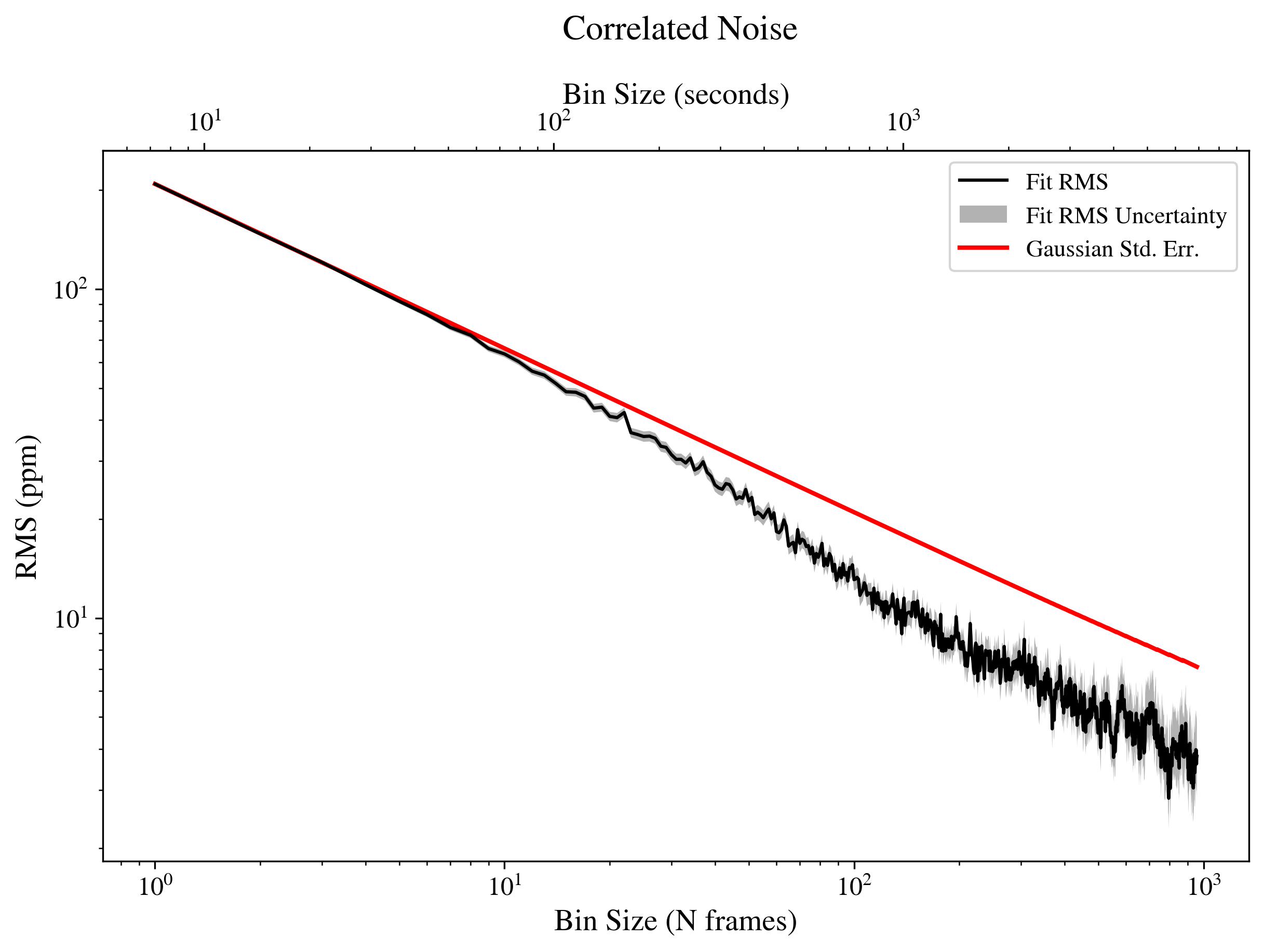}}
    \caption{\textit{Left: } Time-averaged RMS plot of the \texttt{Tiberius} NRS1 white lightcurve residuals. \textit{Right: } As left, but for NRS2.}
    \label{fig:wlc-allan}
\end{figure}



\begin{figure}[h!]
    \centering
    \includegraphics[width=0.95\textwidth]{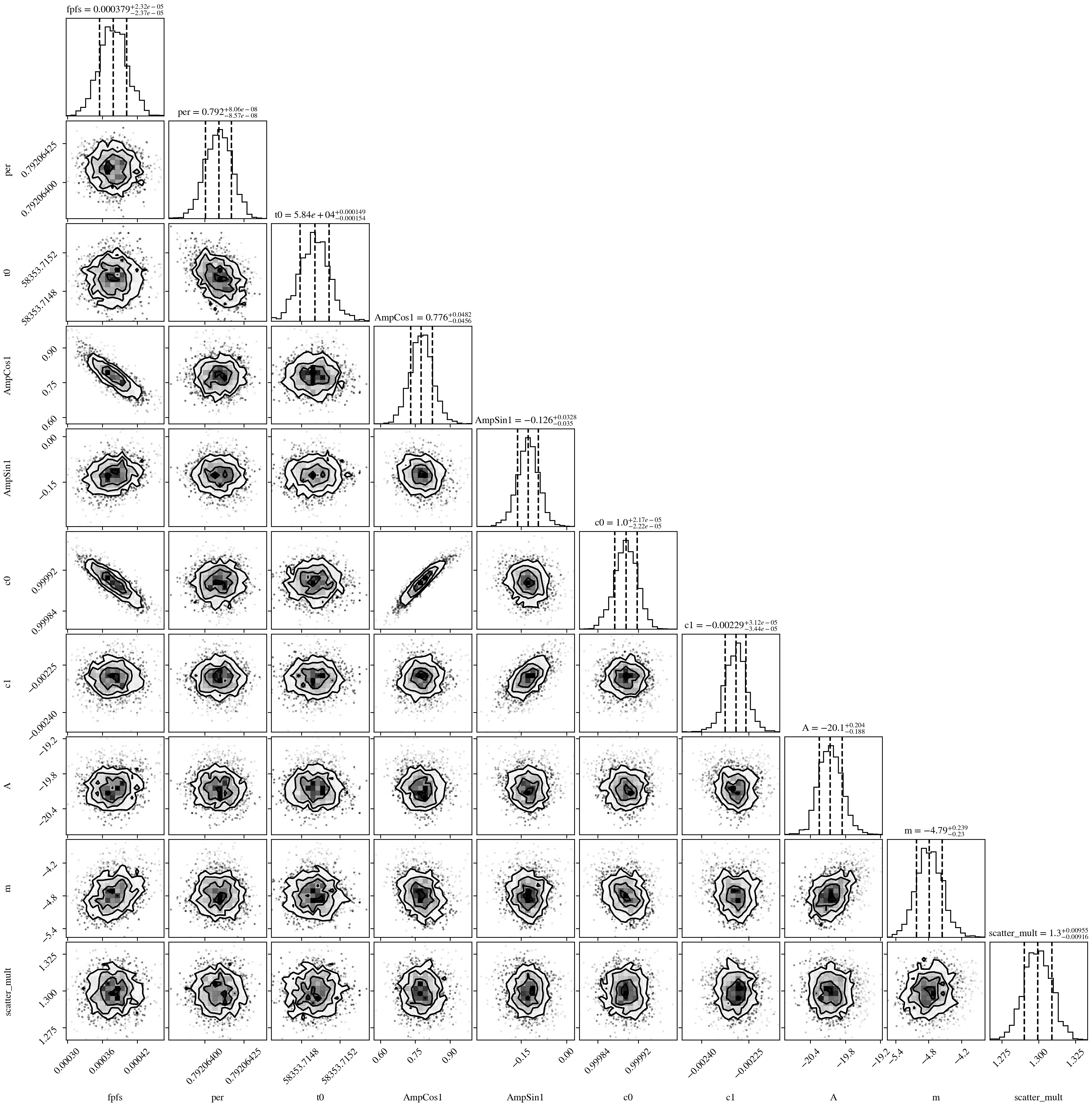}
    \caption{Posterior distributions and covariances for the \texttt{Eureka!} NRS1 lightcurve fit.}
    \label{fig:nrs1-corner}
\end{figure}

\begin{figure}[h!]
    \centering
    \includegraphics[width=0.95\textwidth]{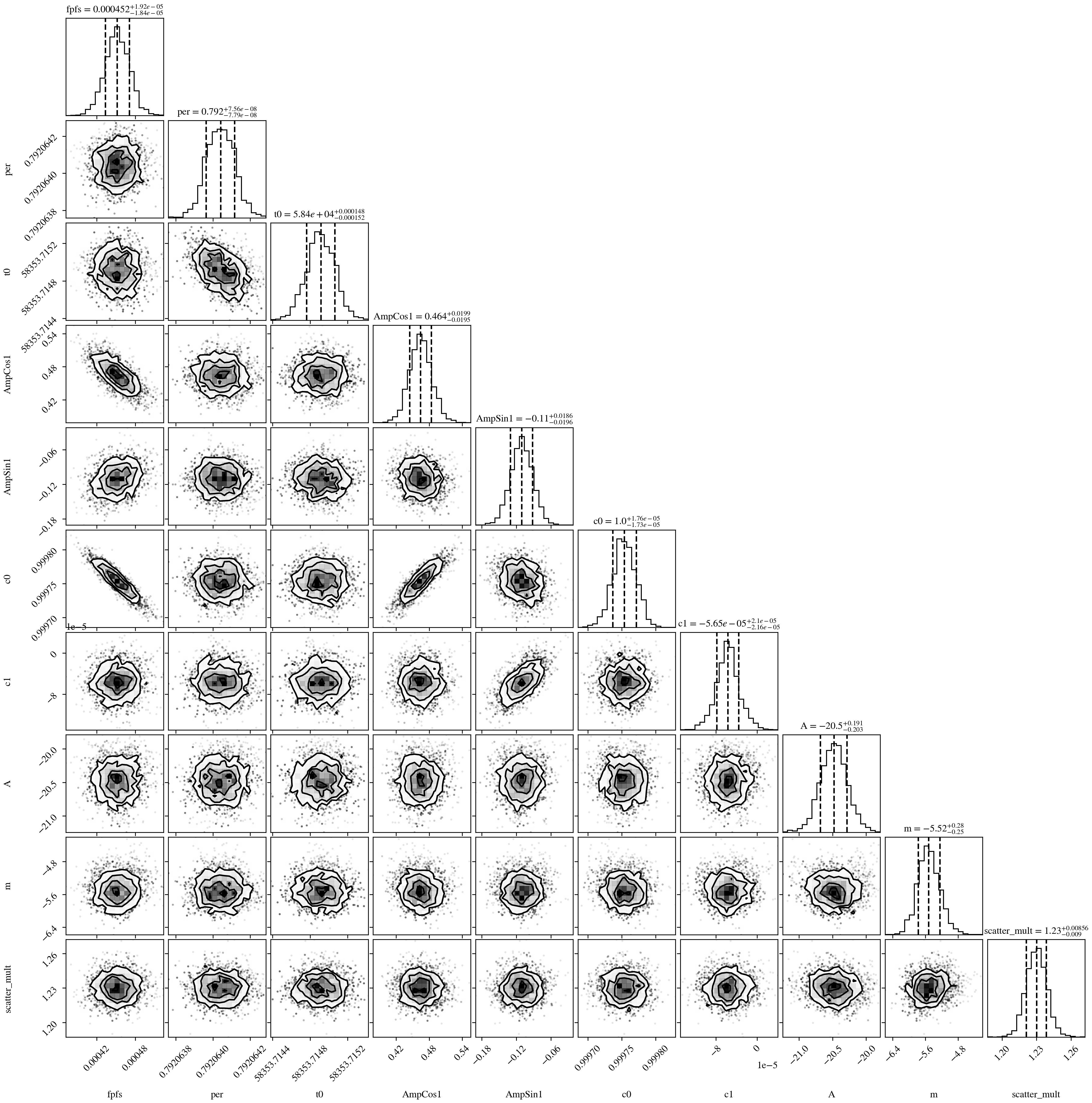}
    \caption{As Fig. \ref{fig:nrs1-corner}, but for NRS2.}
    \label{fig:nrs2-corner}
\end{figure}


\bibliography{bibliography}{}
\bibliographystyle{aasjournalv7}



\end{document}